\documentclass[article]{aastex631}
\usepackage[utf8]{inputenc}
\usepackage{graphicx} 
\usepackage{subfigure}
\usepackage{gensymb}
\usepackage{multirow}
\usepackage[table,xcdraw]{xcolor}
\usepackage[a4paper, total={6in, 9in}]{geometry}
\usepackage[utf8]{inputenc}
\usepackage{amsmath}
\usepackage{amssymb}
\usepackage{empheq}
\usepackage{cancel}
\usepackage{float}
\usepackage{framed}
\usepackage{natbib}
\usepackage{epstopdf}
\usepackage{comment}

\usepackage[titletoc]{appendix}

\begin{document}

\title{On the weakly nonlinear evolution of the thermal mode leading to condensations in astrophysical plasmas}

\author{Jaume Terradas}
\author{Varsha Felsy}
\author{Ramon Oliver}
\affiliation{Departament de Física, Universitat de les Illes Balears, 07122 Palma de Mallorca, Spain}
\affiliation{Institute of Applied Computing \& Community Code (IAC3), Universitat de les Illes Balears, Spain}

\begin{abstract}
Thermal instability in radiatively cooling astrophysical plasmas is often treated with linear stability theory, but the transition from linear growth of the thermal (entropy) mode to condensed structures is governed by intrinsically multiscale, early-time nonlinear dynamics. We study the weakly nonlinear evolution of the thermal mode in a compressible, thermally conducting gas with volumetric heating and optically thin cooling. 
Our approach combines: (i) a zero-dimensional reduction that exposes the minimal phase-space structure---equilibria, stability, and bifurcations; (ii) direct numerical integration of the full one-dimensional hydrodynamic equations, initialized with a pure thermal-mode eigenfunction; and (iii) an analytical regular-perturbation expansion that systematically extends the linear thermal-mode solution. 
In one dimension, simulations show that a single-mode description rapidly fails: velocity steepens, density localizes, mean pressure changes, and spectral power cascades to higher wavenumbers. Analytically, we compute the second-order correction to the thermal-mode eigenfunction and identify two key features: a slaved harmonic at twice the linear wavenumber from quadratic self-interactions, and a spatially uniform, nonlinearly forced component that drives a change of the mean pressure during weakly nonlinear evolution while conserving the mean density. 
At higher orders, perturbative terms scale as $e^{2\sigma t}$, $e^{3\sigma t}$, etc., so slaved harmonics eventually outgrow the primary $e^{\sigma t}$ mode with growth rate $\sigma$. This growth hierarchy causes regular perturbation theory to fail in finite time and marks the onset of fully nonlinear dynamics. Our results analytically link linear thermal instability to condensation formation, identifying harmonic generation and mean-state evolution as the key mechanisms in this transition.

\end{abstract}


\section{Introduction}

Radiative heating and cooling are primary regulators of the structure, dynamics, and phase organization of diffuse astrophysical plasmas. This is manifest across a broad spectrum of environments—including the atomic interstellar medium, the intracluster medium of galaxy clusters, and stellar coronae—all of which exhibit multiphase structure arising from the interplay between fluid compressibility and non-adiabatic energy exchange. Thermal instability, long recognized as a central component of the classical theory of the multiphase interstellar medium, particularly within the framework developed by \citet{mckeeostriker1977}, can, in gravitationally stratified atmospheres such as those of galaxy clusters, drive multiphase condensation when radiative cooling proceeds sufficiently rapidly relative to the relevant dynamical timescales \citep[e.g.,][]{sharmaetal2010}. Closely analogous processes operate in magnetically structured stellar coronae, where localized departures from thermal equilibrium trigger catastrophic cooling and the subsequent formation of cool, dense condensations \citep[see the recent review by][]{keppensetal2025}.

The primary linear mechanism underlying this behavior is the thermal mode of a radiatively cooling fluid, investigated in detail in the seminal work of \citet{field1965} \citep[see also][]{parker1953}. Unlike acoustic modes, the thermal mode is non-propagating and is associated with an entropy perturbation whose temporal evolution is governed by the local balance between radiative heating and cooling. When this mode is linearly unstable, it leads to the exponential growth of thermodynamic perturbations and, eventually, to the formation of dense condensations. In the isobaric regime—typically realized when the sound-crossing time is much shorter than the radiative cooling time—instability arises if a small decrease in temperature increases the net radiative energy loss at approximately constant pressure. From a physical standpoint, a slightly cooler fluid element must undergo compression to preserve pressure equilibrium with its surroundings; the resulting increase in density enhances radiative cooling, thereby amplifying the initial perturbation and driving runaway condensational growth. The corresponding growth rate is determined by the thermodynamic derivatives of the net cooling function and is effectively decoupled from wave-propagation phenomena, a feature that sharply distinguishes the thermal mode from purely dynamical instabilities.

Thermal conduction introduces a stabilizing characteristic length scale, the Field length, below which conductive heat transport efficiently suppresses local thermal imbalances. Consequently, condensational growth is favored on spatial scales larger than this critical length, imparting a characteristic multiphase structure to the medium. In the nonlinear regime, the instability drives phase segregation: cold, dense condensations develop within a hotter, more diffuse ambient phase, typically maintaining approximate pressure equilibrium with their surroundings over a substantial fraction of their evolution.

Beyond the linear framework originally developed by Field, and extended by \citet{balbus1986,watersproga2019,falleetal2020, felsyetal2026}, subsequent analytical and numerical investigations have explored the nonlinear evolution of thermally unstable gases in greater detail. In particular, \citet{meersonetal1993} and \citet{aransonetal1993,meersonetal1996} demonstrated that, for suitably simplified radiative cooling prescriptions, the nonlinear development of the thermal mode can proceed in a self-similar fashion and lead to finite-time density blow-up, thereby emphasizing the intrinsically collapse-like nature of condensations driven by radiative energy losses. More recently, \citet{watersproga2019,watersproga2023} examined thermal instability in both hydrodynamic and magnetized flows, with a particular focus on stratified and accreting environments. Their results show that, although the thermal mode is defined as a local instability, its nonlinear saturation and morphological outcome are strongly modulated by the global geometry, gravitational stratification, shear, and anisotropic transport processes, implying that condensation in realistic astrophysical settings is inherently multi-scale. Nonlinear simulations in two and three spatial dimensions that include optically thin radiative losses applicable to coronal conditions were carried out by \citet{claeskeppens2019,claesetal2020,hermanskeppens2021}. These studies consistently found that condensations initially develop preferentially in directions perpendicular to the local magnetic field, after which they are destabilized and fragmented by thin-shell instabilities. Extending this work to fully three-dimensional geometries, \citet{claesetal2020} demonstrated that thin-shell instabilities generate fine-scale structure and cause the resulting condensation fragments to effectively ‘follow’ the magnetic field lines, even though the emergent strand-like features do not remain strictly aligned with the originally imposed uniform background field.

Despite substantial progress in characterizing both the linear regime and the fully nonlinear dynamics of condensation, the intermediate, weakly nonlinear stage of evolution remains comparatively underexplored from a systematic analytical perspective. The primary objective of the present study is to analyze the weakly nonlinear evolution of the thermal mode and to characterize the early-time dynamics that steer the system toward condensation. Our approach is predominantly analytical and employs a regular perturbation expansion, in which finite yet small entropy perturbations are systematically represented in terms of a controlled amplitude parameter. Within this framework, we derive nonlinear corrections to the linear thermal-mode evolution and reveal the mechanisms by which weakly nonlinear effects alter the trajectory toward condensation. By integrating linear stability theory, regular perturbation analysis, and insights from reduced phase-space models, this work seeks to develop a unified analytical description of the weakly nonlinear evolution of the thermal mode and to elucidate its role in initiating condensation in thermally unstable astrophysical plasmas.

\section{Basic Governing equations}

We consider a compressible gas governed by the one-dimensional nonlinear hydrodynamic partial differential equations in the absence of gravitational forces. This basic 1D framework isolates the leading-order, field-aligned thermodynamic evolution of a plasma confined within a strongly magnetized flux tube. It represents the dominant competition among radiative losses, external or internal heating, thermal conduction, pressure-gradient forces, and mass redistribution, while systematically neglecting higher-order effects associated with transverse structuring and magnetic back-reaction. The conservation laws for mass, momentum, and energy (expressed here in terms of the gas pressure) are given by the following partial differential equations
\begin{align}
    \frac{\partial \rho}{\partial t} &= -\frac{\partial (\rho v)}{\partial x}, \label{eq:mass}\\
    \rho \frac{\partial v}{\partial t} &= - \rho v \frac{\partial v}{\partial x} - \frac{\partial p}{\partial x}, \label{eq:mom}\\
    \frac{\partial p}{\partial t} &= -\frac{\partial (p v)}{\partial x} + (\gamma - 1)\left(- p \frac{\partial v}{\partial x} + H - \rho^2 \Lambda(T) + \frac{\partial}{\partial x}\!\left(\kappa(T)\frac{\partial T}{\partial x}\right)\right). \label{eq:temp}
\end{align}
Here, \(\rho\), \(v\), and \(p\) denote the mass density, flow velocity, and gas pressure, respectively. These equations are closed by the ideal-gas equation of state, $ 
p = \frac{R}{\bar {\mu}} \rho T$, 
where $R$ denotes the specific gas constant referred to the proton mass and $\bar {\mu}$ is the dimensionless mean molecular weight.

In the pressure (or, equivalently, internal energy) equation, the source and sink terms comprise a spatially uniform volumetric heating rate, \(H\); radiative energy losses appropriate for an optically thin plasma, expressed as \(\rho^{2}\Lambda(T)\); and a conductive heat-flux contribution governed by the Spitzer thermal conductivity, \(\kappa(T)=\kappa_{00} T^{5/2}\). It is the inclusion of these non-ideal contributions to the pressure equation that renders the problem intrinsically rich and mathematically intricate, particularly in relation to the formation and growth of thermal instabilities and the subsequent onset of condensations.

\section{The zero-dimensional model}

Although the preceding partial differential equations involve spatial derivatives, it is instructive to first analyze the most elementary configuration. To this end, we neglect the spatial dependence of all variables by imposing $\partial_x = 0$. Under this assumption, the governing equations simplify to
\begin{align}
    \frac{\partial \rho}{\partial t} & = 0 \;\Rightarrow\; \rho = \rho_0 = \text{const},\label{eq:dens0}\\
    \rho \frac{\partial v}{\partial t} & = 0 \;\Rightarrow\; v = \text{const}, \\
    \frac{\partial p}{\partial t} & = (\gamma - 1)\big(H - \rho^2 \Lambda(T)\big).
\end{align}
The last equation is decoupled from the first two. Invoking the ideal gas law at constant density to enforce Eq.~(\ref{eq:dens0}), it is convenient to recast this relation as an evolution equation for the temperature,
\begin{align}
\frac{dT}{dt} = f(T),
\label{eq_firstorder}
\end{align}
where
\begin{align}
f(T) = \frac{\bar\mu}{R}\,\frac{1}{\rho_0}(\gamma - 1)\big(H - \rho_0^2 \Lambda(T)\big).
\end{align}
This yields a first-order autonomous ordinary differential equation, where the term “autonomous” signifies that $f(T)$ does not depend explicitly on $t$.

From a physical perspective, the assumption of constant density implies that the system is investigated in the isochoric limit within this reduced (zero‑dimensional) formulation. It should further be emphasized that, at the level of a linearized description, this is equivalent to restricting the analysis to the homogeneous mode characterized by $k=0$, i.e., a perturbation with infinite wavelength.

\subsection{Equilibrium points and linear analysis}

The equilibrium (fixed) points of the system at temperature $T_0$ satisfy that the right-hand side of Eq.~(\ref{eq_firstorder}) vanishes, i.e. $H=\rho_0^2 \Lambda_0$. Thus, we simply need to determine when $f(T)=0$. The equilibrium points depend on the value of $H$, the reference density $\rho_0$, and the functional form of $\Lambda(T)$. Here we use \citet{athay1986} radiative losses, but the analysis is completely general.

The stability of the system is analyzed by linearizing Eq.~(\ref{eq_firstorder}) in the vicinity of the equilibrium points or states defined by \(T = T_0\). For this purpose, we consider the Taylor series expansion of the radiative loss function,
\begin{align}
    \Lambda(T) = \Lambda(T_0) + \Lambda'(T_0)\,(T - T_0) + \frac{1}{2}\Lambda''(T_0)\,(T - T_0)^2 + \dots \,,\label{eq:radlossexp}
\end{align}
and introduce a perturbative decomposition of the temperature of the form \(T = T_0 + T_1(t)\), with \(|T_1| \ll T_0\). In the following, we denote \(\Lambda(T_0)\) by \(\Lambda_0\) and adopt an analogous notation for its derivatives.

To first order, the linearised equation reads
\begin{align}
\frac{dT_1}{dt}=-\frac{\bar \mu}{R} \rho_0 (\gamma-1) \Lambda'_0\,T_1,
\end{align}
whose solution is
\begin{align}
T_1(t)=T_{10} \, e^{ \sigma t}. \label{eq:exp}
\end{align}
with
\begin{align}
     \sigma=-\frac{\bar \mu}{R} \rho_0 (\gamma-1) \Lambda'_0=-\frac{\rho_0^2 T_0}{p_0} (\gamma-1) \Lambda'_0.\label{eq:growth}
\end{align}
It follows that if $\Lambda'_0>0$ (and thus $\sigma<0$), the solution exhibits an exponential decay in the vicinity of $T_0$, implying that the equilibrium is linearly stable. In this regime, pressure and temperature perturbations evolve in such a way as to counterbalance the imposed heating. Strictly speaking, an infinite time is required for the system to return exactly to equilibrium, since the trajectory approaches $T_0$ only asymptotically. In applied contexts, however, it is customary to introduce an operational criterion (for instance, reaching 99.9\% of the asymptotic temperature) and to consider the system as having effectively attained its final state once this criterion is satisfied. We designate the physical process by which the system approaches equilibrium as relaxation.

By contrast, if $\Lambda'_0<0$ (so $\sigma>0$), the temperature perturbation grows exponentially in time and the equilibrium point $T_0$ is unstable. In that case the system cannot counterbalance the constant heating and evolves toward another state, which may correspond to a different stable equilibrium. It is worth noting that a nonzero  perturbation is required to escape from the unstable equilibrium: in the absence of perturbations, the equilibrium is maintained indefinitely. Consequently, the initial perturbation amplitude affects the time required for the system to settle into a new stable equilibrium; this is analyzed later. 

\begin{figure}
    \centering
    \includegraphics[width=0.5\linewidth]{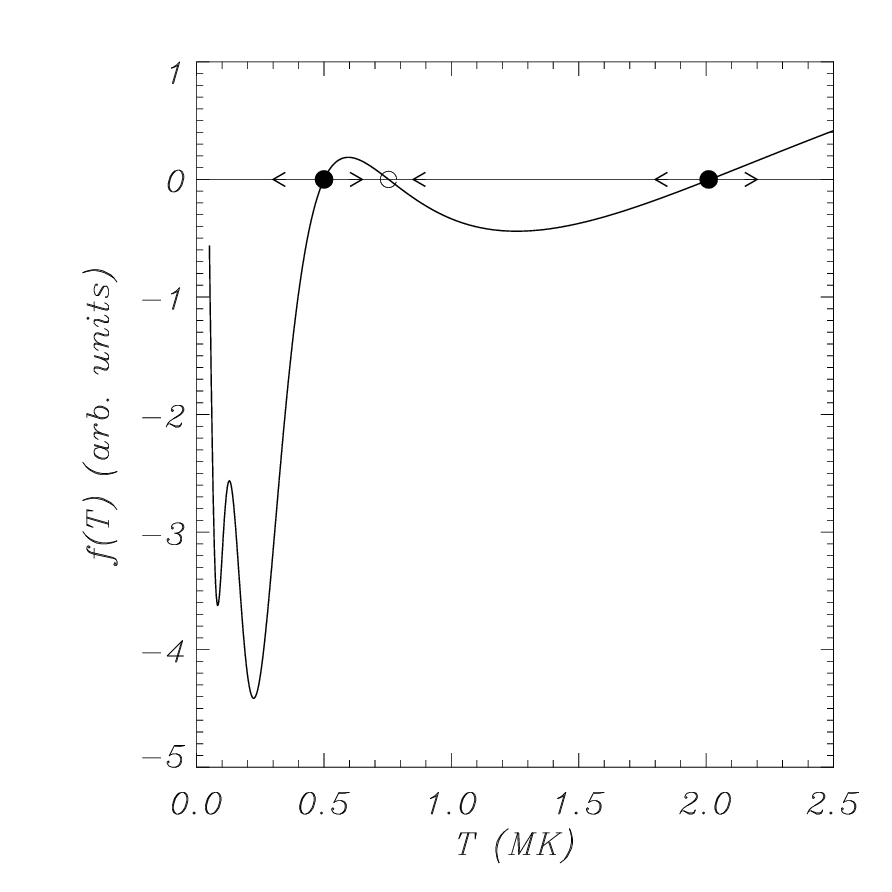}
    \caption{$f(T)$ as a function of $T$ for a specific choice of the parameters $H$ and $\rho_0$ ($\rho_0=4\times 10^{-13}\rm \,kg\, m^{-3}$, $T_0=5\times 10^5 \rm \, K$, and $H=\rho_0^2 \Lambda(T_0)=2.41\times 10^{-7} \rm \, W \, m^{-3}$. Under these conditions, the system exhibits two thermally unstable equilibrium points, one located at exactly $5\times 10^5\,\text{K}$ and another approximately at $2\times 10^6\,\text{K}$ (indicated by filled circles), and one thermally stable equilibrium point at approximately $7.5\times 10^5\,\text{K}$ (indicated by an open circle). The arrows denote the direction of the system’s evolution in temperature space, determined by the sign of $f(T)$.}
    \label{fig:phasediagram}
\end{figure}

Once the equilibrium points have been determined, the sign of $f(T)$ on either side of each equilibrium already yields substantial information about the system’s dynamics, without the need to explicitly solve the ODE. This is precisely the objective of the qualitative theory of differential equations in mathematics. An illustrative example is provided by the phase-line diagram in Figure~\ref{fig:phasediagram}. According to this diagram, if the system is perturbed to a temperature of $1\times 10^6$ K, its subsequent evolution drives it toward the stable equilibrium at $7.5\times 10^5$ K (see the arrows); an analogous behaviour is observed for a perturbation to $6\times 10^5$ K. In contrast, if the perturbation places the system at temperatures above $2\times 10^6$ K, the temperature increases monotonically and does not approach any stable equilibrium (at least within the temperature range represented in the figure). For initial conditions corresponding to temperatures slightly below the unstable equilibrium at $2\times 10^6$ K, the system evolves toward the stable equilibrium at $7.5\times 10^5$ K, i.e.\ it relaxes to a substantially lower temperature. In this context, the trajectory connecting an unstable equilibrium to a stable equilibrium is referred to as a heteroclinic orbit.

We can investigate how the number and nature of the solutions vary as a parameter in Eq.~(\ref{eq_firstorder}), for example $H$, is modified. It is straightforward to show that in the vicinity of extrema of the radiative losses, where $\Lambda'_0 = 0$, a small perturbation in $H$ can induce the creation or annihilation of pairs of equilibrium points, one stable and the other unstable. This behaviour is characteristic of a saddle–node bifurcation. The process is clearly illustrated in Figure~\ref{fig:phasediagram}: for instance, if the heating is reduced so that the maximum of $f(T)$ near $6\times 10^5$ K lies below the zero line, the corresponding pair of equilibria (one stable and one unstable) vanishes.

Unfortunately, the qualitative analysis of the autonomous system defined by Eq.~(\ref{eq_firstorder}) cannot be straightforwardly extended to the one-dimensional configuration considered in the subsequent sections, because in this case the governing equations do not possess a sufficiently simple structure to allow for an analogous treatment.

From the physical point of view it is useful to introduce the 
the specific entropy of an ideal gas,
\begin{align}
s= c_v \ln\!\bigl(p \rho^{-\gamma}\bigr) + s_0,\label{eq:entropy0}
\end{align}
which, in the particular case of constant mass density, reduces to
\begin{align}
s = c_v \ln T + \bar{s}_0.
\end{align}
Consequently, the entropy variation of the gas depends solely on the initial, $T_u$, and final temperatures, $T_s$, and is given by
\begin{align}
\Delta s = c_v \ln\!\left(\frac{T_s}{T_u}\right),
\end{align}
and can therefore take either positive or negative values. This can be directly applied to the qualitative evolution of the temperature of the system described in Figure~\ref{fig:phasediagram}.

Because the sign of the entropy change is identical to the sign of the temperature change, as
\begin{align}
    \frac{ds}{dt}\equiv c_v\frac{1}{T} \frac{dT}{dt},
\end{align}
the entropy of the gas increases when the net heating rate exceeds the radiative cooling rate (see Eq.~(\ref{eq_firstorder})), and decreases when radiative cooling dominates over heating. This behavior does not represent a violation of the second law of thermodynamics, since the gas does not constitute an isolated system. It exchanges energy with an external heating source and loses energy through radiation. Accordingly, the entropy of the gas, considered as an open subsystem, is not required to increase monotonically; only the entropy of the total system (gas plus environment) is constrained to do so.

\subsection{The numerical solution of the ODE}

\begin{figure}
    \centering{
    \includegraphics[width=0.495\linewidth]{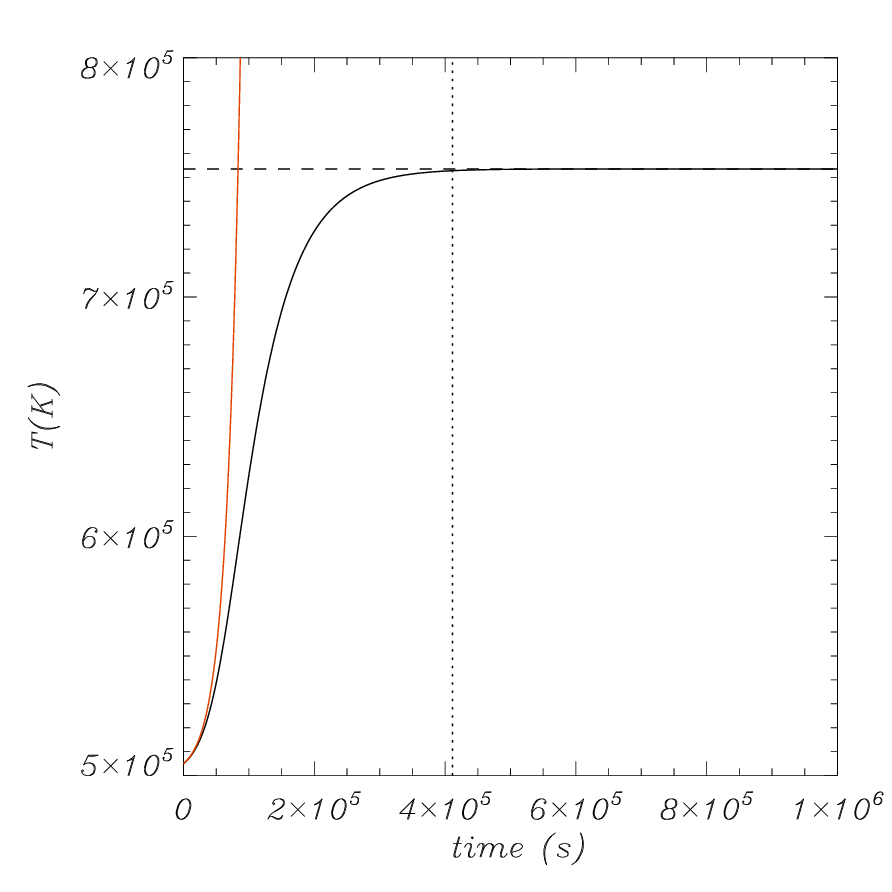}
    \includegraphics[width=0.495\linewidth]{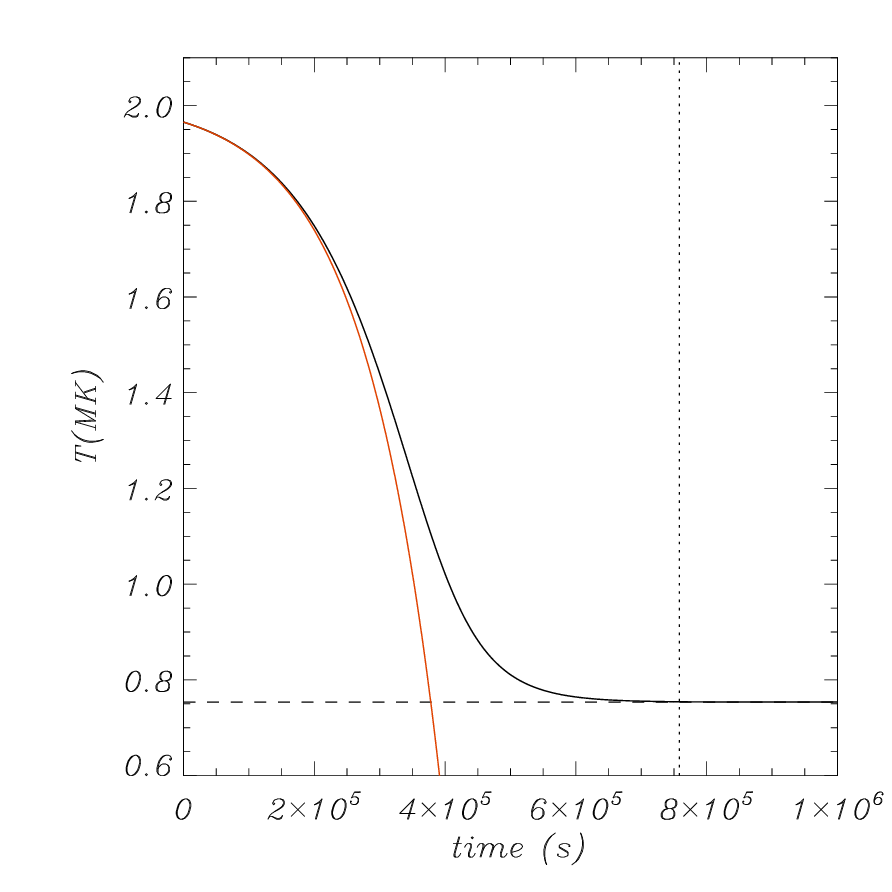}}
    \caption{Left panel: temporal evolution from an initial temperature slightly higher than that of the unstable equilibrium at $5\times 10^5$ K toward the higher-temperature stable equilibrium at approximately $7.5\times 10^5$ K (see dashed line and Figure~\ref{fig:phasediagram}). Right panel: temporal evolution from an initial temperature slightly lower than that of the unstable equilibrium at $2\times 10^6$ K toward the same stable equilibrium at approximately $7.5\times 10^5$ K, as in the left panel. The solid black curves represent the complete numerical solutions, whereas the red curves indicate the exponential behavior predicted by the linear theory in the vicinity of the initial (unstable) equilibria; see Eq.~(\ref{eq:exp}). The vertical dotted lines mark the times estimated from Eq.~(\ref{eq:tstatio}) under the assumption that the departure of the temperature from the final equilibrium value is $0.1\%$.}
    \label{fig:timeevol}
\end{figure}

Once we have provided a qualitative description of our zero-dimensional model, we proceed to its quantitative analysis. 
To examine the temporal evolution of the system from a prescribed initial temperature, we solve Eq.~(\ref{eq_firstorder}) numerically, since $f(T)$ is, in general, not a simple monotonic function. Numerical solutions for the two distinct initial conditions previously discussed are presented in Figure~\ref{fig:timeevol}. In the first case, the system evolves toward a higher temperature, which we denote as the saturation value, corresponding to a new equilibrium state, whereas in the second case the opposite behavior is observed, with the temperature decreasing from an initially higher value to a lower one. In the subsequent one-dimensional simulations, in which the density is allowed to vary, this latter regime is what we refer to as condensation. Under such conditions, the plasma becomes cooler and denser than its surroundings. In the present zero-dimensional analysis, however, the density is held fixed and is not allowed to evolve. In Figure~\ref{fig:timeevol}, we also show the theoretical predictions obtained from the linearized form of Eq.~(\ref{eq_firstorder}). As expected, at sufficiently short times the numerical solutions are accurately reproduced by these linear approximations, because the departures from the initially unstable temperatures remain small and the assumptions underlying the linear analysis are fulfilled. Once the temperature has deviated sufficiently from its initial value, however, nonlinear effects become significant and the linear approximation no longer provides an adequate description of the system’s evolution.

Another fundamental aspect concerns the characteristic time required for the system to evolve from a prescribed initial condition to its final, asymptotically stable equilibrium state. As illustrated in Figure~\ref{fig:timeevol}, this characteristic time depends on both the initial and the final equilibrium points. It can be computed directly by integrating the governing autonomous ordinary differential equation given in Eq.~(\ref{eq_firstorder}), yielding
\begin{align}
t_{s} = \int_{T_u \pm T_{\epsilon u}}^{T_s \mp T_{\epsilon s}} \frac{1}{f(T)}\,dT,\label{eq:tstatio}
\end{align}
where \(T_s\) denotes the final stable equilibrium temperature and \(T_u\) the initial unstable equilibrium temperature, perturbed by a fluctuation \(T_{\epsilon u}\) (which is not necessarily small). It is important to underscore that, for the determination of this characteristic time, the explicit solution \(T(t)\) of the evolution equation is not required. As discussed previously, the system requires an infinite time to attain the exact equilibrium state. For practical purposes, we therefore define the “final” state as the instant at which \(T\) enters a small neighborhood \(T_s \mp T_{\epsilon s}\) of the stable equilibrium temperature \(T_s\). The choice of sign depends on whether the trajectory approaches \(T_s\) from below or from above. 

The values obtained from the evaluation of the integral for the two cases shown in Figure~\ref{fig:timeevol} are indicated in the panels by vertical dotted lines. We adopt as an operational criterion that the temperature deviation from its asymptotic (equilibrium) value is $0.1\%$. As is evident, the corresponding times furnish a robust quantitative estimate of the characteristic timescale associated with the transition between the initial and final states.

Note that in general, the integral given by Eq.~(\ref{eq:tstatio}) must be evaluated numerically. Nevertheless, if one introduces a suitably simple piecewise parametrization of the radiative losses \citep[for example, ][]{hildner1974}, the integral can be computed in closed analytical form. In contrast, for the condensation problem in one spatial dimension (1D), no comparably simple closed-form solution can be obtained.

\begin{figure}
    \centering
    \includegraphics[width=0.65\linewidth]{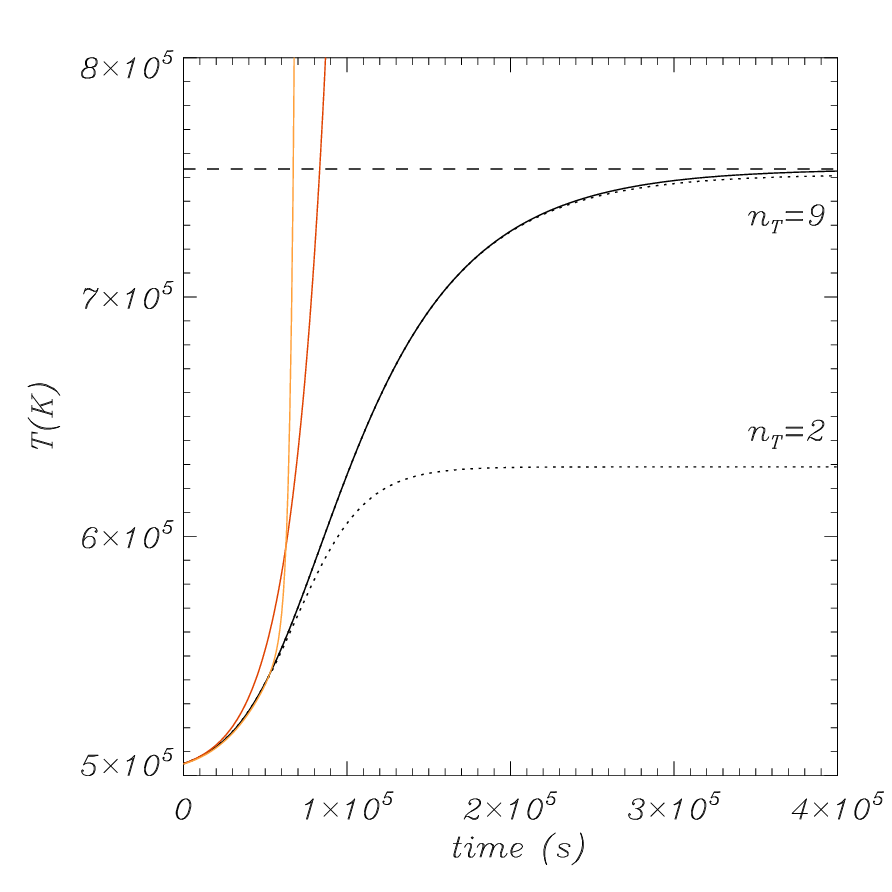}
    \caption{Temporal evolution of the system obtained from the full numerical solution (solid black line), compared with the response predicted by the regular perturbation method truncated after the first term (red line) and after seven terms (orange line). The dotted lines correspond to the full numerical solution employing a Taylor expansion of the radiative-loss function up to second order ($n_T=2$) and to ninth order ($n_T=9$).}
    \label{fig:comparregul}
\end{figure}

Finally, it is instructive to solve the equation numerically by employing a Taylor expansion of the radiative-loss function, truncated at order $n$, as in Eq.~(\ref{eq:radlossexp}). When only a limited number of terms is retained, the resulting solution curve does not resemble those shown in Figure~\ref{fig:timeevol}. Although these truncated approximations exhibit saturation, they neither reproduce the correct saturation level nor capture the transient evolution obtained from the full numerical solution (see the dotted line in Figure~\ref{fig:comparregul} that saturates around $6.3\times 10^5$ K). We find that, in general, the inclusion of up to nine terms is required to obtain satisfactory agreement (see the dotted line in Figure~\ref{fig:comparregul} that saturates around $7.5\times 10^5$ K).  These results illustrate an important limitation of low-order local reductions. A quadratic or cubic Taylor approximation about the initial unstable equilibrium may reproduce the earliest departure from that state, but it need not capture either the transient evolution or the location of a distant stable equilibrium. Consequently, a low-order Landau-type normal form should not generally be expected to describe the complete evolution toward the asymptotic thermal state when the temperature excursion is large. This observation does not invalidate amplitude equations within their usual near-threshold, small-amplitude regime; rather, it shows that their extrapolation to the fully developed transition can be quantitatively misleading. An analogous qualification applies to Ginzburg–Landau descriptions, whose validity additionally requires a marginal instability and slowly varying spatial modulation.


\subsection{An analytical approximation: the regular perturbation approach}\label{regularapproach0}
Although the full numerical solution yields direct information about the temporal evolution of the system, it remains instructive to construct analytical approximations. The problem considered here, in particular, provides a convenient testbed for the regular perturbation method, which is likewise employed in the full one-dimensional configuration. We introduce the expansion
\begin{align}
    T = T_0 + \epsilon T_1 \, e^ {\sigma t} + \epsilon^2 T_2 \, e^{2 \sigma t} + \epsilon^3 T_3 \, e^{3 \sigma t} + \dots
\end{align}
and substitute this ansatz into Eq.~(\ref{eq_firstorder}), again using the Taylor expansion of the radiative loss function. The regular perturbation procedure consists of solving the resulting hierarchy of equations order by order in $\epsilon$, implying that the solution depends smoothly on the control parameter $\epsilon$. At zeroth order  the governing equation is identically satisfied, whereas at first order we recover the linear analysis given by Eqs.~(\ref{eq:exp}) and (\ref{eq:growth}). At general order $n$, the temporal dependence is $e^{n \sigma t}$, and the corresponding amplitude is determined by the solutions obtained at lower orders, which appear as inhomogeneous (driving) terms. In particular, for $n=2$ and $n=3$ we obtain
\begin{align}
    T_2=-\frac{T_0^2 \rho_0 (\gamma-1)\Lambda''_0}{4 \frac{R}{\bar \mu}\sigma+2 \rho_0 (\gamma-1) \Lambda'_0}=\frac{T_0^2 \Lambda''_0}{2 \Lambda'_0},
\end{align}
\begin{align}
    T_3=\frac{(\gamma -1) \rho_0 T_0^3 \left((\gamma -1) \rho_0 \left(3 \Lambda''^2_0-\Lambda ^{(3)}_0 \Lambda'_0\right)-2 \frac{R}{\bar \mu} \sigma \Lambda ^{(3)}_0\right)}{6 \left(2 \frac{R}{\bar \mu} \sigma+(\gamma -1) \rho_0 \Lambda '_0\right) \left(3
   \frac{R}{\bar \mu} \sigma+(\gamma -1) \rho_0 \Lambda '_0\right)}=\frac{T_0^3}{12 \Lambda'^2_0}\left(3 \Lambda''^2_0+\Lambda'_0\Lambda ^{(3)}_0 \right).
\end{align}
For simplicity, in the previous expansion we have imposed the condition $T_1 = T_0$, with $\epsilon$ representing the deviation from this reference state. An illustrative example of the decomposition is provided in Figure~\ref{fig:comparregul}. As the number of terms retained in the expansion increases, the approximate solution reproduces the full solution over progressively longer time intervals, although it eventually diverges. Accurately capturing the behavior of the full solution at intermediate times requires a substantially larger number of terms. It should be emphasized that the temporal evolution of the instability exhibits a growth rate lower than that predicted by linear stability theory, as illustrated in Figure~\ref{fig:comparregul}. This behavior contrasts with the one-dimensional configuration analyzed later, in which the instability amplitude increases more rapidly than the exponential rate predicted by the corresponding linear analysis.

It is essential to recognize that the regular perturbation method may not be applicable over the entire temporal interval under consideration. In particular, the associated asymptotic expansion fails to remain uniformly valid in time once successive terms increase in magnitude at a sufficiently rapid rate. The increasingly rapid exponential growth of successive nonlinearly forced contributions imposes a fundamental restriction on the applicability of the regular perturbation method. To formulate a precise criterion for the loss of uniformity, we analyze the ratio of two arbitrary consecutive terms in the expansion:
\begin{align}
    \frac{\epsilon^n |T_n| e^{n \sigma t}}{\epsilon^{n-1} |T_{n-1}| e^{(n-1) \sigma t}}
    = \epsilon \left|\frac{T_n}{T_{n-1}}\right| e^ {\sigma t},
\end{align}
which is evidently not constant, as it grows exponentially in time and the factor $\left|T_n/T_{n-1}\right|$ typically depends on $n$. Consequently, there exists a critical time $t_n$ at which this ratio becomes of order unity:
\begin{align}
    t_n = \frac{1}{\sigma} \ln\left(\frac{1}{\epsilon}\left|\frac{T_{n-1}}{T_n}\right|\right).\label{eq:breakreg}
\end{align}
For $t \ll t_n$, the perturbation series is asymptotically ordered and thus well behaved. When $t \sim t_n$, the contribution of the term of order $n$ becomes comparable in magnitude to that of the term of order $n-1$, and the perturbation expansion ceases to yield a reliable approximation. For $t \gg t_n$, the series becomes completely disordered and is no longer of practical utility.

Therefore, once the amplitudes $T_n$ have been determined, it becomes necessary to compute the characteristic times $t_n$ and compare them with the physical time $t$ in order to verify whether the series expansion remains valid at the time of interest. For the particular example illustrated in Figure~\ref{fig:comparregul}, this issue is not especially critical; however, as we shall demonstrate for the one-dimensional configuration, the consequences of the breakdown of the regular perturbative scheme are substantially more severe and reveal the strongly nonlinear nature of the problem.

\section{The one-dimensional model}

We now allow for spatial variability of the physical fields in the \(x\)-direction. This generalization of the model permits a more detailed examination of compressibility and thermal conduction effects, which were not represented in the previously considered, more restrictive formulation that assumed invariance with respect to \(x\). The system is confined to a domain of finite length \(L\), with impermeable, thermally insulating boundaries. As a result, the total mass of the system is conserved, although it may be redistributed non-uniformly along the spatial coordinate. This redistribution constitutes the principal consequence of the excitation of the thermal mode in the system and gives rise to a pattern-formation problem \citep[see][]{manneville1990, crosshohenberg1993} that may ultimately lead to the emergence of condensations.

\subsection{The linear stability analysis}

To address the problem, we begin by analysing its linearized formulation, adopting an approach analogous to that used in the zero-dimensional case, and carrying out a perturbative expansion of the governing equations in the small parameter \(\epsilon\). The linearization of the governing equations for the one-dimensional configuration has been derived previously; however, for completeness, the corresponding system, consistently expanded to second order in \(\epsilon\), is reported in Appendix~\ref{sec:app1}. The resulting linear system yields the classical cubic dispersion relation, originally examined in detail by \citet{field1965} and reproduced in Appendix~\ref{sec:app2}.  \citet{felsyetal2026} have recently demonstrated that, in general, the dispersion relation admits either two acoustic modes and one thermal mode or three thermal modes. The present work concerns the former scenario (one thermal mode plus two acoustic waves), and our attention is mostly restricted to the excitation and evolution of the thermal mode. The acoustic branches fall outside the scope of the present study and will therefore not be discussed further. A detailed delineation of the parameter regimes in which all three modes are simultaneously present is provided in \citet{felsyetal2026}.

It is straightforward to demonstrate \citep[see, for example,][]{watersproga2019,felsyetal2026} that, for the thermal mode, the solution of the linearised equations up to order $\epsilon$ can be written as
\begin{align}\label{eq:rhocond}
\rho(x,t)&=\rho_0+\epsilon\rho_0 \cos(k_0 x) e^{\sigma t}=\rho_0+\epsilon\rho_{11} \cos(k_0 x) e^ {\sigma t} ,\\ 
v(x,t)&=v_0-\epsilon v_c \sin(k_0 x) e^ {\sigma t}=v_0+\epsilon v_{11} \sin(k_0 x) e^ {\sigma t} , \label{eq:vcond}\\
p(x,t)&=p_0-\epsilon\rho_0 v_c^2 \cos(k_0 x) e^ {\sigma t}=p_0+\epsilon p_{11} \cos(k_0 x) e^ {\sigma t} , \label{eq:pcond}\\
T(x,t)&=T_0-\epsilon T_0 \left(\gamma \frac{v_c^2}{c_s^2}+1\right)   \cos(k_0 x) e^ {\sigma t}=T_0+\epsilon T_{11}\cos(k_0 x) e^ {\sigma t}.\label{eq:tcond}
\end{align}
In this expression, we have introduced the coefficients $\rho_{11}$, $v_{11}$, $p_{11}$, and $T_{11}$ in order to simplify the notation. In this context, the growth rate  $\sigma$ is a real and positive quantity for the thermal mode (and complex for the acoustic modes). The characteristic velocity is defined as $v_c = \sigma/k_0$, and $\epsilon$ denotes the dimensionless amplitude of the perturbation. The equilibrium is static ($v_0=0$), and the domain is $-L/2\leq x\leq L/2$. We impose reflecting boundary conditions, which in the present one-dimensional model are equivalent to the line-tying conditions used here, namely
\begin{equation*}
 v=0,\qquad  \frac{\partial \rho}{\partial x}=0,\qquad \frac{\partial p}{\partial x}=0
 \quad\text{at }x=\pm L/2.
\end{equation*}
The vanishing velocity at the ends expresses line-tying in this model, while the zero gradients of density and pressure are the corresponding reflecting conditions adopted for the thermodynamic variables. These gradients imply $\frac{\partial T}{\partial x}=0$ through the ideal gas law and hence zero conductive heat flux. We select the mode with $k_0=2\pi/L$, the lowest nonzero wavenumber in the symmetry class with even thermodynamic variables and odd velocity about $x=0$. This mode satisfies the reflecting conditions and is also periodic with period $L$. The preceding expressions correspond to the solution of the first-order equations presented in Appendix~\ref{sec:app1}.

The strictly homogeneous ($k=0$) perturbation deserves separate consideration. At fixed total mass, it satisfies $\rho_1=v_1=0$ and $p_1/p_0=T_1/T_0\propto e^{Dt}$, with $D=-(\gamma-1)\rho_0^2T_0\Lambda'_0/p_0$, the isochoric growth rate in Eq.~(\ref{eq:growth}). It is an admissible linear eigenfunction in our finite, uniform domain: it satisfies the reflecting boundary conditions and has finite spatial norm. This observation is relevant to the discussion of the isochoric catastrophic cooling mode by \citet{watersstricklan2025} and \citet{keppensetal2025continuum}. The latter study finds that the proposed isochoric mode is absent from the normal-mode spectrum of the stratified configurations considered there. A uniform pressure and temperature perturbation need not satisfy the linear equations or boundary conditions of a non-uniform coronal loop. Thus, the admissibility of the homogeneous mode depends on the equilibrium and boundary conditions, and is not restricted mathematically to an infinite uniform medium. The existence of this eigenmode in the spectrum does not imply its excitation. In fact, no independently evolving isochoric mode is identified in our one-dimensional simulations or in the weakly nonlinear solution developed below. The nonlinearly generated mean contribution discussed in Section~\ref{sec:regularapproach} has a different origin and temporal dependence.

Prior to undertaking a detailed analysis of the eigenfunctions introduced above, it is instructive to first evaluate the entropy associated with the thermal mode on the basis of the linear stability analysis. This thermodynamic quantity, defined in Eq.~(\ref{eq:entropy0}), depends explicitly on both spatial position and time, since the pressure and density, given by Eqs.~(\ref{eq:pcond}) and (\ref{eq:rhocond}), exhibit corresponding spatiotemporal dependencies. Remarkably, however, its variation in space and time can be shown to exhibit a particularly simple structure that, to the best of our knowledge, has not previously been reported in the literature. To elucidate this structure, we define the spatially averaged (mean) entropy of the system as
\begin{align}
s_m(t)=\frac{1}{L}\int_{-L/2}^{L/2} s(x,t)\, dx,\label{eq:entropy}
\end{align}
which depends exclusively on time. By expanding in the basis of eigenfunctions and applying the procedure detailed in Appendix~\ref{sec:app3}, one eventually obtains the compact expression taking into account the contribution generated by quadratic products of the linear eigenfunction
\begin{align}
s_m(t)
&\approx c_v \epsilon^2 \frac{1}{4} \gamma
\left(
1 - \gamma \frac{v_c^4}{c_s^4}
\right) e^{2  \sigma t} + s_{m0}.
\end{align}
This relation demonstrates that, in the weakly nonlinear regime, and provided that the term in parentheses remains positive, the spatially averaged entropy grows exponentially in time with a characteristic rate \(2 \sigma\). Consequently, although the thermal mode itself is amplified at the rate \(\sigma\), the mean specific entropy increases at twice this rate. It should further be emphasized that a temporal decrease of the mean specific entropy is admissible when the factor in parentheses becomes negative, which occurs if \(v_c/c_s > \gamma^{-1/4}\). As in the zero-dimensional case, this behavior does not imply any violation of the second law of thermodynamics, which constrains only the entropy evolution of the gas–radiation system considered as a strictly isolated whole. Once radiative processes are included, the gas alone no longer constitutes a thermodynamically isolated system, even if it is mechanically confined within a closed container or, in the present context, within a domain of fixed spatial extent.

Focusing again on the eigenfunctions for the wavenumber $k_0$, a positive density perturbation near $x=0$ enhances the optically thin radiative losses through their quadratic dependence on density. Under the thermally unstable conditions considered here, the resulting net cooling favors a decrease in temperature and pressure. The associated pressure gradients drive converging flows toward the cooling region, further enhancing the density and radiative losses. This positive feedback is consistent with the relative signs of the density, velocity, pressure, and temperature perturbations in Eqs.~(\ref{eq:rhocond})--(\ref{eq:tcond}). These signs describe the coupled eigenmode rather than a strict temporal ordering of the individual perturbations. It is important to emphasize that the initial perturbation excites only the finite-wavenumber thermal eigenmode at $k_0$. It does not directly excite the linear isochoric eigenmode at $k=0$, since the spatial averages of the first-order density, pressure, and velocity perturbations vanish. Moreover, because the equilibrium is homogeneous, Fourier components with different wavenumbers are decoupled at the linear level, so the primary thermal eigenmode cannot transfer amplitude to the isochoric eigenmode through linear evolution. The spatially uniform pressure contribution generated at nonlinear order must therefore be distinguished from the excitation of an independent linear isochoric instability.
 
 Our aim, however, is to extend the analysis beyond the linear regime, employing analytical techniques wherever feasible. Before undertaking this generalization, we first present numerical solutions of the governing partial differential equations. This intermediate step enables a more transparent physical interpretation of the subsequent analytical extension, which is then subjected to quantitative validation through direct comparison with the numerical results.

\subsection{Numerical solution of the PDEs}\label{sec:numsol}

We address the fully time-dependent nonlinear problem defined by Eqs.~(\ref{eq:mass})--(\ref{eq:temp}) by exciting the thermal mode as an initial perturbation superposed on an equilibrium background state. This initial-value problem is solved numerically with the MolMHD code \citep[see details in][]{bonaetal09}, which has been extended to include additional source terms accounting for external heating, radiative energy losses, and thermal conduction. A central aspect of the numerical setup is that the thermal-mode eigenfunctions, given by Eqs.~(\ref{eq:rhocond})–(\ref{eq:tcond}), are imposed as initial perturbations at $t = 0$ in the simulations. This approach enables us to isolate and examine exclusively the influence of the thermal mode on the system dynamics. The MolMHD simulations implement the reflecting boundary conditions specified above. In our one-dimensional configuration these implement line-tying at the ends of the domain, with the thermodynamic variables satisfying the specified zero-gradient conditions. Moreover, for the selected symmetry class, these reflecting (line-tied) conditions are equivalent to periodic boundary conditions: the thermodynamic variables are even and the velocity is odd about the domain center, with the corresponding reflection symmetry at each boundary. The nonlinear equations preserve this symmetry for the smooth symmetric evolution considered here, and all generated harmonics, including the spatially uniform component, satisfy both sets of conditions. This equivalence justifies the Fourier decomposition used below.

The parameters adopted in the following numerical experiments are not intended to represent a specific structure, but rather to provide a representative thermally unstable plasma configuration in which the nonlinear evolution of the thermal mode can be studied in a general setting. In particular, the relatively large spatial scales considered here are chosen so that the fundamental wavelength remains larger than the Field length (equivalently, $k_0<k_F$, see Appendix~\ref{sec:app2}), ensuring that the thermal mode is not suppressed by thermal conduction. This allows us to focus on the development of the instability and on the generation of nonlinear harmonics and mean-state modifications, while still retaining thermal conduction in the governing equations.

\begin{figure}
    \centering
    \includegraphics[width=0.5\linewidth]{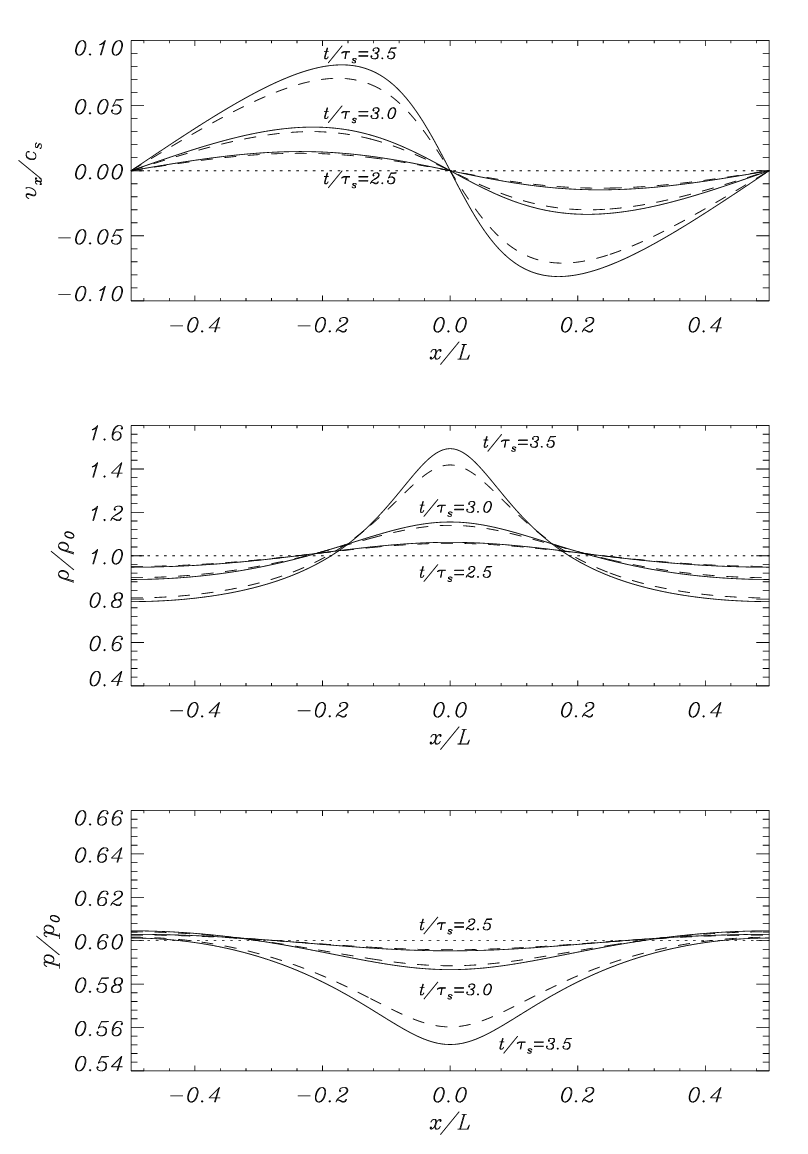}
    \caption{Spatial profiles of the velocity, mass density, and pressure fields obtained from numerical simulations at three distinct times are shown (solid curves: simulations without thermal conduction; dashed curves: simulations including thermal conduction). In these simulations, the initial perturbation corresponds to a purely thermal mode, prescribed by Eqs.~(\ref{eq:rhocond})–(\ref{eq:tcond}) with $\epsilon = 0.001$. The horizontal dotted line denotes the initial equilibrium state. The velocity field satisfies nodal (vanishing) boundary conditions at the edges of the computational domain, whereas the density, pressure, and temperature fields attain extrema at these locations. The spatial coordinate is normalized to $L$, the system size, and time is normalized to $\tau_s = L / c_s$. The adopted equilibrium parameters are $\rho_0 = 4\times 10^{-13}\,\rm kg\,m^{-3}$, $T_0 = 2\times 10^6\,\rm K$, and a domain length $L = 2\times 10^{10}\,\rm m$, which yield a sound speed of $c_s = 235.4 \,\rm km\, s^{-1}$. The volumetric heating rate is assumed to be spatially and temporally uniform, $H = \rho_0^2 \Lambda(T_0)=2.43\times 10^{-7} \rm \, W \, m^{-3}$.}
    \label{fig:simuevol}
\end{figure}

\begin{figure}
    \centering
    \includegraphics[width=0.5\linewidth]{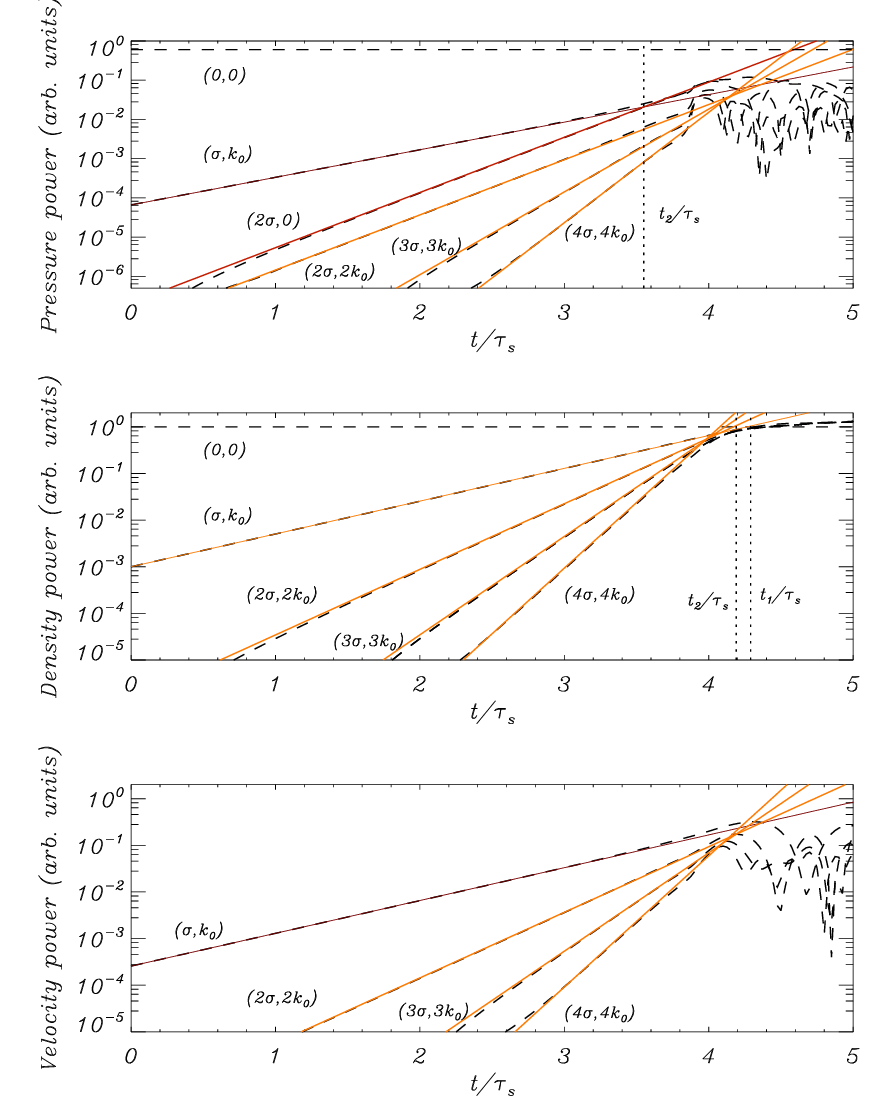}
    \caption{Temporal evolution of the amplitudes associated with the first five Fourier modes (dashed lines), as obtained from the numerical simulation without thermal conduction partially displayed in Figure~\ref{fig:simuevol}. The colored solid curves denote the corresponding theoretical predictions, derived from the analytical estimates presented in Section~\ref{sec:regularapproach}. The ordered pairs in parentheses specify, respectively, the growth rate and the wavenumber of each mode. An analogous diagram is obtained when thermal conduction is included in the model.}
    \label{fig:Fouierk}
\end{figure}

\subsubsection{Case 1}

The outcomes of a representative numerical experiment are presented in Figure~\ref{fig:simuevol}, where both configurations—with and without thermal conduction—are analyzed. The figure shows the temporal evolution of the perturbation amplitude, which initially undergoes exponential growth from its sinusoidal seed and subsequently exhibits a gradual departure from the linear regime. As the system evolves, the velocity profile develops shock-like structures characterized by pronounced spatial gradients, while the spatially averaged gas pressure undergoes a substantial net decrease. At the same time, the mass density becomes increasingly concentrated near the center of the computational domain, accompanied by a corresponding depletion toward the boundaries. As expected, thermal conduction leads to a reduction in the amplitude of all variables at all times.
\begin{figure}
    \centering
    \includegraphics[width=0.5\linewidth]{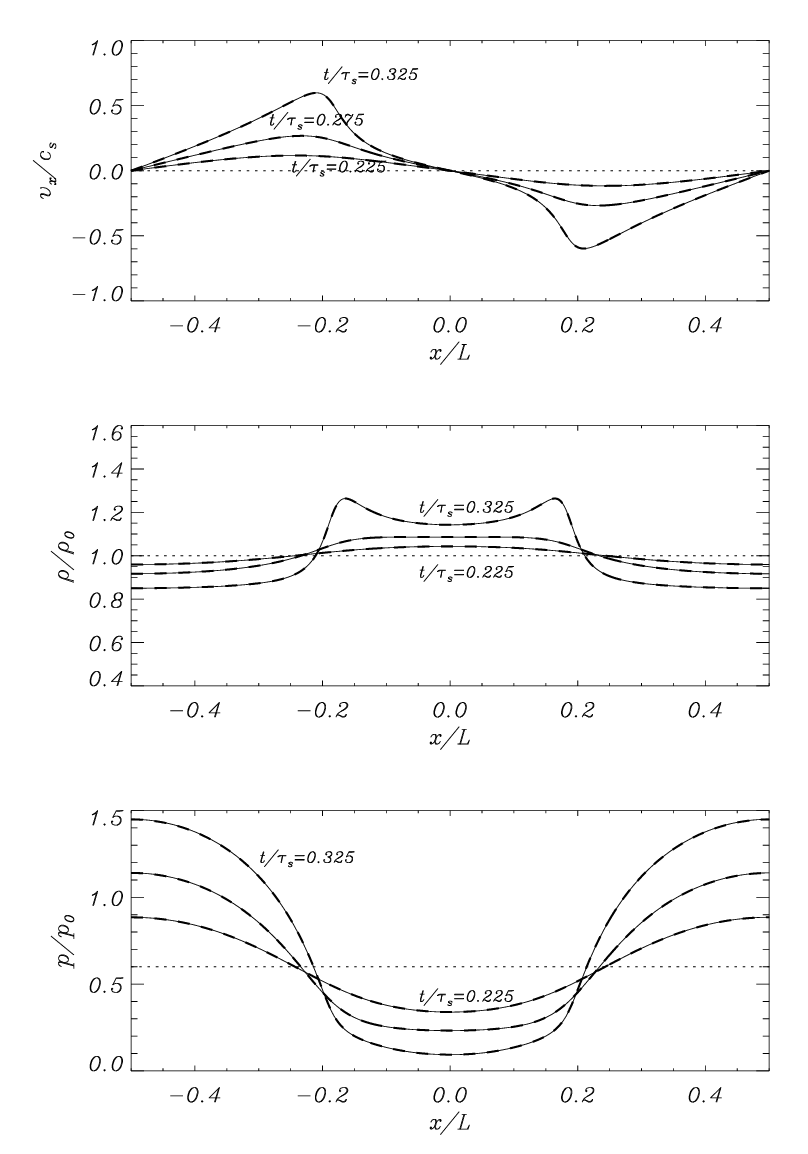}
    \caption{Same as in Figure~\ref{fig:simuevol}, but with the domain length of the system increased by a factor of twenty relative to that employed in Case 1, such that the corresponding fundamental wavenumber is reduced by the same factor. In this configuration, the influence of thermal conduction is comparatively less significant.}
    \label{fig:simuevol1}
\end{figure}

A systematic and convenient method for quantifying these features is to analyze the Fourier amplitudes associated with each wavenumber. These amplitudes are obtained by applying a Fast Fourier Transform (FFT) in the $x-$direction to the relevant fields at every time step. Figure~\ref{fig:Fouierk} presents the temporal evolution of the Fourier amplitudes for the different wavenumbers of the pressure, density, and velocity fields, thereby providing a compact characterization of the system’s dynamics in Fourier space. Because the vertical axes of these plots employ a logarithmic scale, straight lines with positive slopes correspond to exponential temporal growth. This behavior is observed for the dominant mode at wavenumber $k_0$ in all variables, and is associated with the thermally unstable mode that is precisely  initially perturbed at $t=0$. It is further observed that modes with wavenumbers $2k_0$, $3k_0$, and higher harmonics are subsequently excited. These modes initially exhibit amplitudes smaller than that of the thermally unstable fundamental mode, but they are characterized by steeper slopes in the corresponding curves. Their amplitudes exhibit exponential slopes $2\sigma$, $3\sigma$, $\dots$, reflecting the temporal dependence of the nonlinear forcing generated by products of the primary thermal mode, as indicated in the labels of each curve of Figure~\ref{fig:Fouierk}.

A distinctive property of the system is that the gas pressure develops a spatially uniform Fourier component ($k=0$) in addition to the higher spatial harmonics. Its departure from the equilibrium pressure exhibits an $e^{2\sigma t}$ dependence in the weakly nonlinear regime. This contribution is not a harmonic of the linear isochoric mode: it is generated by the quadratic coupling of the $+k_0$ and $-k_0$ Fourier components of the primary thermal eigenfunction. The corresponding same-sign couplings generate the second spatial harmonic at $2k_0$, with the same temporal exponent. Both are slaved nonlinear responses rather than independent linear instabilities with growth rate $2\sigma$. In particular, although the uniform pressure contribution shares the spatial structure of the linear isochoric eigenmode, its temporal dependence is determined by the quadratic forcing, not by the intrinsic isochoric growth rate $D$. Importantly, in neither Case 1 nor Case 2 do we identify a separate contribution growing at the linear isochoric rate $D=\sigma(0)$; nor do we find a zero-wavenumber contribution growing at the primary finite-wavenumber rate $\sigma=\sigma(k_0)$. Instead, the observed mean-pressure evolution in the weakly nonlinear regime is consistent with the forced $e^{2\sigma t}$ contribution predicted by our analytical solution. Thus, there is no evidence for the excitation of an independent linear isochoric instability in these simulations. The mean density remains fixed by mass conservation, and the mean velocity vanishes by symmetry. The uniform pressure contribution modifies the mean thermodynamic state, so the assumption of a time-independent spatially averaged pressure is not exact, even when an approximately isobaric treatment is useful \citep{meersonetal1993,aransonetal1993,meersonetal1996}.

Beyond a characteristic temporal threshold, the initially well-ordered arrangement of nonlinearly excited modes becomes disrupted, and the system enters a strongly nonlinear dynamical regime that may eventually lead to saturation and the establishment of a new stable equilibrium (not shown in Figure~\ref{fig:Fouierk}). This transition is clearly discernible in Figure~\ref{fig:Fouierk}, commencing at approximately $t = 4\tau_s$ and persisting thereafter. A detailed analysis of this strongly nonlinear regime, including the full developed condensation, lies outside the primary scope of the present study.

\begin{figure}
    \centering
    \includegraphics[width=0.5\linewidth]{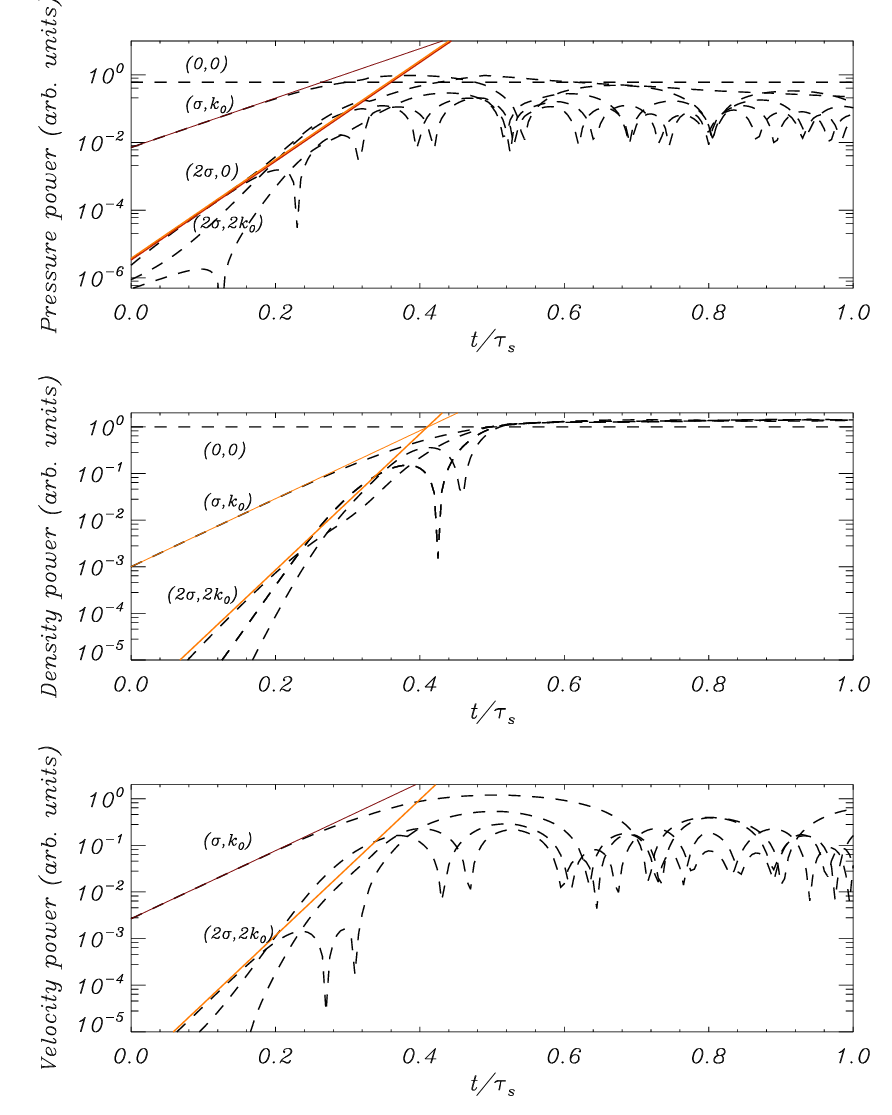}
    \caption{Same as in Figure~\ref{fig:Fouierk} but now the domain length of the system is increased by a factor of twenty relative to that employed in Case 1, implying that the corresponding fundamental wavenumber is reduced by the same factor.}
    \label{fig:Fouierk1}
\end{figure}

\subsubsection{Case 2}

We now consider the configuration in which the wavenumber is reduced relative to that adopted in Case 1. The corresponding simulation results are presented in Figure~\ref{fig:simuevol1}. Although the initial perturbation is identical to that employed in the previous case, the ensuing temporal evolution is qualitatively different. Specifically, the density profile first develops two off-center maxima, rather than a single maximum at the center of the domain. These lateral condensations subsequently propagate inward and eventually merge at the center, yielding a single, centrally localized condensation (not shown in the figure). Moreover, in contrast to Case 1, the spatially averaged gas pressure in Case 2 increases from the outset of the numerical evolution, with no initial decrease. Although Figure~\ref{fig:simuevol1} illustrates a later stage of the evolution, direct examination of the numerical mean pressure confirms that this increase is already present at the earliest times. In the strictly linear approximation, the mean pressure is constant because the first-order pressure perturbation has zero spatial average. The observed early increase is therefore a nonlinear effect, in agreement with the second-order analytical prediction derived in Section~\ref{sec:regularapproach}, even while the primary mode remains accurately described by linear theory.

It is furthermore important to note that the influence of thermal conduction is substantially weaker than in Case 1. This behavior can be understood from the scaling properties of the characteristic timescales involved: the conductive timescale scales as \(L^{2}\), whereas the sound-crossing timescale scales linearly with \(L\). Accordingly, their ratio, \(\tau_{\mathrm{cond}}/\tau_{s}\), is proportional to \(L\). Thus, increasing the characteristic length by a factor of twenty, as in Case 2, implies that thermal conduction requires approximately twenty times as many sound-crossing times to smooth perturbations of a given spatial scale.

The temporal evolution of the Fourier-mode amplitudes presented in Figure~\ref{fig:Fouierk1} provides further insight into the dynamics illustrated in Figure~\ref{fig:simuevol1}. A notable characteristic is that, during the early phase of the evolution, around $t = 0.175\tau_s$, the amplitude of the $(3\sigma,3k_0)$ mode in both pressure and velocity surpasses that of the $(2\sigma,2k_0)$ mode. This behaviour contrasts with the configuration analysed in Case 1, where the modal structure exhibited a more orderly hierarchical organisation. The comparatively early dominance of the higher harmonics is consistent with, and likely facilitates, the emergence of the double-peaked density distribution observed in Figure~\ref{fig:simuevol1}.

In conclusion, the numerical identification of modes whose growth rates are integer multiples of \(\sigma\) and whose wavenumbers are integer multiples of \(k_0\) furnishes substantial evidence that these modes are amenable to systematic analytical investigation. Accordingly, the primary objective of the subsequent section is to conduct a rigorous analysis devoted to a detailed characterization of these modes.

\subsection{Weakly nonlinear regime: regular perturbation approach}\label{sec:regularapproach}

To enable further analytical progress, we extend the asymptotic expansion to second order. Specifically, the density is now expressed as
\begin{align}
\rho(t,x)=\rho_0+\epsilon \rho_{11} \cos(k_0 x)\, e^{\sigma t}+\epsilon^2 \bar{\rho}_2(x)\, e^{2 \sigma t}+\cdots, \label{eq:secondorder}
\end{align}
with analogous expansions adopted for the remaining variables. Here, \(\epsilon\) denotes again the small dimensionless perturbation parameter, \(0<\epsilon\ll 1\), and terms of order \(\mathcal{O}(\epsilon^3)\) and higher are systematically neglected.

Substitution of the second-order expansion into Eq.~(\ref{eq:mass}) and ideal gas law, followed by collection of terms at each power of \(\epsilon\), yields a hierarchy of coupled equations that must be satisfied at every perturbative order; the full derivation is provided in Appendix~\ref{sec:app1}. This perturbative framework is directly analogous to the methodology employed in Section~\ref{regularapproach0}. Our main focus is the subsequent stage of the evolution, in which nonlinear effects—first emerging at second order in the perturbation amplitude and neglected in the linear analysis—begin to modify the system dynamics. For the sake of clarity, we initially confine our attention to the case of vanishing thermal conduction.

\subsubsection{Zero thermal conduction}

We analyse the equations at order $\epsilon^2$, given by Eqs.~(\ref{eq:dens2}), (\ref{eq:v2}), and (\ref{eq:press2}) in Appendix~\ref{sec:app1}, with thermal conduction neglected in the latter equation. These equations contain products of first-order perturbations in addition to intrinsically second-order terms. This structure implies that the quadratic forcing, and hence the slaved particular solution (away from resonance), is proportional to $e^{2\sigma t}$, as assumed in Eq.~(\ref{eq:secondorder}). The forced contributions grow at twice the linear growth rate $\sigma$, in agreement with the behavior found in Section~\ref{sec:numsol}. Here we retain the slaved particular solution driven by the quadratic first-order forcing; homogeneous second-order transients associated with the initial-value problem are not included. Upon substituting the first-order solutions from Eqs.~(\ref{eq:rhocond})--(\ref{eq:tcond}) into the second-order equations, and factoring out the known temporal dependence $e^{2 \sigma t}$, we obtain the following ordinary differential equations governing the spatial amplitudes:\begin{align}
    2\sigma\, \bar{\rho}_2(x)&=-k_0 v_c \rho_0\left(\sin^2(k_0x)-\cos^2(k_0x)\right)-\rho_0 \frac{d \bar{v}_2}{d x},\label{eq:second1}\\
    2\sigma\, \bar{v}_2(x)&=-\frac{1} {\rho_0}\frac{d \bar{p}_2}{dx},\label{eq:second2}\\
    2\sigma\, \bar{p}_2(x)&=A \sin^2(k_0x)+B \cos^2(k_0x)+C\bar{\rho}_2+D\bar{p}_2+G\frac{d \bar{v}_2}{d x},\label{eq:second3}
\end{align}
where $A,B,C,D,G$ are coefficients that depend on the equilibrium state, including only the effects of radiative losses. The barred variables depend solely on $x$. The explicit expressions for these coefficients are
\begin{align}
    A &=k_0 \rho_0 v_c^3,\\
    B &=-\gamma k_0 \rho_0 v_c^3\nonumber \\
    &-(\gamma-1)\rho_0^2\left(\Lambda_0-T_0 \Lambda'_0\left(\gamma \frac{v_c^2}{c_s^2}+1\right)+\frac{1}{2}T_0^2 \Lambda''_0\left(\gamma \frac{v_c^2}{c_s^2}+1\right)^2\right),\\
    C&=-(\gamma-1)\rho_0 \Big(2\Lambda_0-T_0\Lambda'_0\Big),\\
    D&=-(\gamma-1)\rho^2_0 \frac{T_0}{p_0} \Lambda'_0,\label{eq:Ddef}\\
    G&=-\gamma p_0.
\end{align}
The system of Eqs.~(\ref{eq:second1})–(\ref{eq:second3}) can be solved in a straightforward manner; the detailed solution procedure is presented in Appendix~\ref{sec:secondorder}. By systematically collecting the contributions at first and second order in $\epsilon$, we obtain the perturbative solution accurate up to $\mathcal{O}(\epsilon^2)$:
\begin{align}
\rho(x,t)&=\rho_0+\epsilon\rho_0  \cos(k_0 x)\, e^ {\sigma t}-\epsilon^2\frac{1}{2}\rho_0\left(\frac{k_0 F}{v_c}-1\right) \cos(2 k_0 x) e^{2 \sigma t},\label{eq:denstot2}\\ 
v(x,t)&=v_0-\epsilon v_c \sin(k_0 x)\, e^ {\sigma t}+\epsilon^2\frac{1}{2} k_0 F \sin(2 k_0 x)\, e^{2 \sigma t}, \\
p(x,t)&=p_0-\epsilon\rho_0 v_c^2  \cos(k_0 x)\, e^ {\sigma t}+\epsilon^2 \frac{1}{2}\left(\frac{A +B }{2\sigma-D}+ v_c\rho_0 k_0 F\cos(2 k_0 x)\right)e^{2 \sigma t}.\label{eq:prestot2}
\end{align}
with $F$ defined in Appendix~\ref{sec:secondorder}.
These results show again that the second-order perturbative corrections grow in time more quickly than the first-order terms, scaling as $e^{2 \sigma t}$ instead of $e^ {\sigma t}$. At first sight, such behavior might appear paradoxical. In a conventional regular perturbation expansion, one usually assumes—often implicitly—that the $n$th-order contribution remains asymptotically smaller than the $(n-1)$th-order one. Yet, in the limit $t \to \infty$, the factor $e^{2 \sigma t}$ will inevitably dominate over $e^ {\sigma t}$, even before higher-order terms are taken into account. Nonetheless, for sufficiently short times, the perturbative hierarchy can still be maintained, as we already observed for the zero-dimensional isochoric model in Section~\ref{regularapproach0}. 

From the pressure expression given in Eq.~(\ref{eq:prestot2}), we deduce that the second-order correction to the pressure modifies the initial equilibrium value $p_0$ through the spatially homogeneous (zero-wavenumber) component
\begin{align}
p_{20}=\frac{1}{2}\frac{A + B}{2\sigma - D}.\label{eq:presmean}
\end{align}
The spatially uniform term in Eq.~(\ref{eq:prestot2}) is proportional to $p_{20}e^{2\sigma t}$ and is entirely determined by the quadratic forcing of the primary finite-wavenumber thermal mode. It is not a freely evolving linear isochoric eigenmode, whose intrinsic growth rate is $D$. No such independent contribution is retained in our analytical expansion or identified in the numerical simulations. The mean-pressure evolution therefore does not require the excitation of the linear isochoric mode, or even that this mode be unstable. In a non-uniform coronal loop, nonlinear forcing may likewise modify spatial averages even if a strictly homogeneous perturbation is absent from the linear spectrum, although the detailed response depends on the equilibrium and boundary conditions.
In the denominator, the term $2\sigma - D$ contains the constant $D$ defined in Eq.~(\ref{eq:Ddef}), which coincides exactly with the growth rate obtained from the zero-dimensional analysis (see Eq.~(\ref{eq:growth})). In the long-wavelength limit, the growth rate $\sigma$ is approximated by Eq.~(\ref{eq:sksmall}), from which it follows that $2\sigma - D > 0$. In fact, our numerical computations indicate that it is strictly positive for all admissible parameter values in our setting, implying the absence of resonances. In contrast, for the numerator we obtain
\begin{align}
A+B=(\gamma-1)\rho_0\left[-\frac{\sigma^3}{k_0^2}+\rho_0\left(-\Lambda_0+T_0\Lambda'_0\Big(\gamma \frac{v_c^2}{c_s^2}+1\Big)-\frac{1}{2}T_0^2\Lambda''_0\Big(\gamma \frac{v_c^2}{c_s^2}+1\Big)^2\right)\right] \, .
\end{align}

For the condensing configurations considered here, with $\Lambda'_0<0$ (so that the isochoric mode is also unstable), this expression is often negative. According to Eq.~(\ref{eq:presmean}), a negative value of \(A+B\) entails a reduction of the spatially averaged gas pressure.  

However, the sign of \(A+B\) is not fixed a priori. The last term in the square brackets is proportional to \(\Lambda''_0\). In the limit \(k_0 \rightarrow 0\), the phase speed \(v_c = \sigma/k_0\) becomes unbounded, such that the term \(-\sigma^3/k_0^2 = -\sigma v_c^2\) scales as \(k_0^{-2}\), whereas the \(\Lambda''_0\)-dependent contribution scales as \((\gamma v_c^2 / c_s^2)^2 \sim k_0^{-4}\). Consequently, at sufficiently long wavelengths, the contribution proportional to \(\Lambda''_0\) always dominates. If \(\Lambda''_0 < 0\), this dominant contribution is positive, which leads to an increase in the spatially averaged pressure. This distinction completely characterizes the difference between Case 1 and Case 2.  

It follows that there exists a critical wavenumber \(k_c\) such that \(A+B=0\). At this wavenumber, which does not admit a simple analytical expression, the spatially homogeneous second-order pressure correction vanishes, implying the absence of any net second-order modification of the mean pressure. For the parameters adopted in the present study, the critical wavenumber is \(2.16\times 10^{-11}\,\mathrm{m}^{-1}\), while the wavenumbers corresponding to Case 1 and Case 2 are \(3.14\times 10^{-10}\,\mathrm{m^{-1}}\) and \(1.57\times 10^{-11}\,\mathrm{m^{-1}}\), respectively. These values are consistent with, and therefore corroborate, the expected behaviour. Note that $k_F$ is primarily the linear conductive-stabilization scale, while $k_c$ is primarily set by the nonlinear radiative balance involving $\Lambda_0$, $\Lambda'_0$, and $\Lambda''_0$. No analogous second-order correction arises in the density field. As discussed previously, total mass is conserved, implying that the spatially averaged density must remain equal to its background value \(\rho_0\), in agreement with Eq.~(\ref{eq:denstot2}).

From the second-order perturbations in pressure and density, the corresponding second-order temperature perturbation is obtained from Eq.~(\ref{eq:appendixT2}) as
\begin{align}
    T_2(x,t)
    &=\frac{1}{2} T_0\left(\frac{1}{p_0}\frac{A + B}{2\sigma-D}
    +\left(\gamma \frac{v_c^2}{c_s^2}
    +1\right)
    + \left[\left(\gamma \frac{v_c^2}{c_s^2}
    +1\right)\frac{k_0 F}{v_c}+\gamma \frac{v_c^2}{c_s^2}\right]\cos(2 k_0 x)\right)
    e^{2 \sigma t}.
    \label{eq:temp2}
\end{align}
Equation~(\ref{eq:temp2}) specifies the temporal evolution of the second-order temperature perturbation, decomposed into a spatially uniform (mean) component—given by the sum of the first three terms in parentheses—and a superimposed sinusoidal component. In this way, it quantifies the influence of net radiative cooling on the thermal response of the system. The sign of the mean temperature tendency is predominantly governed by the combination $A+B$, which appears in the leading term, while the factor $\gamma v_c^2/c_s^2 + 1$ provides an additional positive contribution to the mean temperature correction.
At the particular wavenumber $k_c$ for which $A+B = 0$, the leading contribution to the mean temperature variation vanishes, so that the evolution of the mean temperature is then controlled by the second term and consequently exhibits a net increase over time. Furthermore, there exists a distinct critical wavenumber for which the combined contributions of the first and second terms cancel exactly, implying that the mean temperature remains unchanged at second order.

These analytical results explain the different weakly nonlinear mean-pressure tendencies in Cases 1 and 2 presented in Section~\ref{sec:numsol}. In Case 1, $p_{20}<0$ because the imposed wavenumber exceeds the corresponding critical value, whereas in Case 2, $p_{20}>0$ because the wavenumber lies below the critical threshold. Because the mean correction in Eq.~(\ref{eq:prestot2}) grows as $e^{2\sigma t}$, the sign of $p_{20}$ directly determines the pressure tendency. Thus the slaved solution predicts a monotonic decrease in Case 1 and a monotonic increase in Case 2, even while the primary mode remains accurately described by linear theory. In particular, the predicted increase in Case 2 is consistent with the numerical simulations, which show an increase in the mean pressure from the outset, with no initial decrease. The analytical result applies to the retained particular solution in the weakly nonlinear regime. The analogous mean-temperature tendency follows from Eq.~(\ref{eq:temp2}) for the slaved solution.

\subsubsection{Thermal conduction included}
When thermal conduction is taken into account, the differential order of the pressure equation increases, and the governing system can be written as
\begin{align}
    2\sigma\, \bar{\rho}_2(x)&=-k_0 v_c \rho_0\left(\sin^2(k_0x)-\cos^2(k_0x)\right)-\rho_0 \frac{d \bar{v}_2}{d x},\label{eq:second1c}\\
    2\sigma\, \bar{v}_2(x)&=-\frac{1} {\rho_0}\frac{d \bar{p}_2}{dx},\label{eq:second2c}\\
    2\sigma\, \bar{p}_2(x)&=\tilde A \sin^2(k_0x)+\tilde B \cos^2(k_0x)+C\bar{\rho}_2+D\bar{p}_2+G\frac{d \bar{v}_2}{d x}\nonumber \\&+\tilde H \frac{d^2 \bar{p}_2}{d x^2}+I \frac{d^2 \bar{\rho}_2}{d x^2},\label{eq:second3c}
\end{align}
where the explicit expressions for the modified coefficients are given by
\begin{align}
    \tilde A &=A +(\gamma-1)T_0 k_0^2 \left(\gamma\frac{ v_c^2}{c_s^2}+1\right) \left(2 \kappa_0 +\kappa'_0 T_0 \left(\gamma\frac{ v_c^2}{c_s^2}+1\right)\right),\\
    \tilde B &=B-(\gamma-1)T_0 k_0^2 \left(\gamma\frac{ v_c^2}{c_s^2}+1\right) \left(2 \kappa_0 +\kappa'_0 T_0 \left(\gamma\frac{ v_c^2}{c_s^2}+1\right)\right),\\
    \tilde H&=(\gamma-1)\kappa_0 \frac{T_0}{p_0},\\
    I&=-(\gamma-1)\kappa_0 \frac{T_0}{\rho_0}.
\end{align}
We denote the quantity $\kappa(T_0)$ by $\kappa_0$ and employ an analogous notation for its derivatives, that is, we write $\kappa'_0 = \frac{d\kappa}{dT}\big\vert_{T=T_0}$. It is worth noting that $I/C=1/k^2_F$
, so that the ratio of these coefficients directly contains the conductive stabilization length associated with the Field criterion.

The analogue of Eq.~(\ref{eq:secondpres}) in the presence of thermal conduction is a fourth-order ordinary differential equation, in contrast to the second-order form obtained in the non-conductive case. Nonetheless, its solution retains essentially the same functional dependence on space and time, differing only in the numerical values of the associated coefficients. It can be shown that the pressure is now given by
\begin{align}
    p_2(x,t)=\frac{1}{2}\left(\frac{A+B}{2\sigma-D}+ \frac{\tilde{R}-Q}{ \frac{4I}{\sigma^2} k_0^4-4 M k_0^2+(D-2\sigma)}\cos(2 k_0 x)\right)e^{2 \sigma t},\label{eq:secondpcond}
\end{align}
where
\begin{align}
    M&=\frac{C}{4 \sigma^2}-\frac{G}{2\sigma\rho_0}+\tilde H,\\
    Q&=\frac{C}{2 \sigma} k_0 v_c \rho_0-\tilde{A}-2I  \rho_0  k_0^2,\\
    \tilde{R}&=-\frac{C}{2 \sigma} k_0 v_c \rho_0-\tilde{B}+2I  \rho_0  k_0^2.
\end{align}
Equation~(\ref{eq:secondpcond}) explicitly accounts for the influence of thermal conduction on the amplitude of the pressure perturbation, thereby allowing a direct comparison with the non-conductive expression, Eq.~(\ref{eq:secondpresnoc}) (which is recovered in the limit $\kappa_0 = 0$). We focus on the contribution of the first term, whose functional form is identical to that in the non-conductive case; see Eq.~(\ref{eq:presmean}). 
Although the value of $\sigma$ formally differs from its counterpart in the absence of conduction, for the specific equilibrium configuration under consideration the value obtained from the dispersion relation including thermal conduction is practically indistinguishable from that obtained when thermal conduction is neglected. For Case 1, the relative difference in $\sigma$ is approximately $2\%$, whereas for Case 2 it is below $0.1\%$. Consequently, for the configuration considered here, since $\sigma$, $A$, and $B$ exhibit only negligible variations, the impact of thermal conduction on the evolution of the mean pressure is not particularly significant.

It is worth noting that 
$\tilde{A}+\tilde{B}=A+B$, since the explicit conductive contributions to $\tilde{A}$  and $\tilde{B}$  cancel exactly. This reflects the fact that thermal conduction acts as a spatial divergence and, under zero heat-flux boundary conditions, does not contribute directly to the domain-averaged energy balance; its influence on the mean pressure enters only indirectly through the modification of the thermal-mode eigenvalue and eigenfunction. For the two cases considered here these modifications are small, explaining the weak influence of conduction on the mean pressure during the weakly nonlinear stage.

\subsubsection{Higher-order contributions}\label{sechighord}

Having determined the temporal and spatial dependences up to second order, the analysis can be systematically extended by incorporating higher-order contributions, without the necessity of explicitly solving the associated ordinary differential equation at each perturbative order. It has been shown that, up to second order in \(\epsilon\), the expansion can be written in the form
\begin{align}
    a_{00}
    + \epsilon\, a_{11} \cos(k_0 x)\, e^ {\sigma t}
    + \epsilon^2 \Big( a_{20} + a_{22} \cos(2 k_0 x)\Big) e^{2 \sigma t},
    \label{eq:dens2ndord}
\end{align}
and, on the basis of these results, the higher-order dependence can be inferred to exhibit the generic structure
\begin{align}
    \epsilon^3 \Big( a_{31} \cos(k_0 x) &+ a_{33} \cos (3 k_0 x)\Big) e^{3 \sigma t}\nonumber \\
    &+ \epsilon^4 \Big( a_{40} + a_{42} \cos(2 k_0 x) + a_{44} \cos (4 k_0 x)\Big) e^{4 \sigma t}
    + \cdots,
    \label{eq:denshighord}
\end{align}
where \(a_{ij}\) denote the expansion coefficients associated with the density and pressure fields. An analogous hierarchy is obtained for the velocity field, in which sine functions replace cosine functions, in accordance with the respective parity properties of the solutions. The first subscript \(i\) in \(a_{ij}\) specifies the perturbative order in the small parameter \(\epsilon\), whereas the second subscript \(j\) labels the spatial harmonic with wavenumber \(j k_0\). The coefficients \(a_{ij}\) are computed using a computer algebra system such as \textsc{Mathematica}, thereby reducing the likelihood of errors in the cumbersome analytical expressions that arise at higher orders.

At fourth order, an additional spatially uniform ($k=0$) contribution to the pressure and temperature is generated, supplementing the second-order mean-state correction. As at second order, there is no corresponding correction to the mean density or mean velocity. This is a further forced contribution, with temporal dependence $e^{4\sigma t}$, rather than a freely evolving linear isochoric eigenmode. 


\subsection{Comparison of numerical and analytical results}

In Figures~\ref{fig:Fouierk} and \ref{fig:Fouierk1}, the colored solid curves represent the predictions obtained from the analytical estimates derived in the Section~\ref{sec:regularapproach}, enabling a direct quantitative comparison with the numerical results presented in Section~\ref{sec:numsol}. The exponential amplification of the perturbations appears as a linear dependence on time when plotted on a logarithmic scale. The excellent agreement between the two approaches provides strong evidence for the validity and consistency of the analytical framework. Both the growth rates (slopes) and the amplitudes exhibit very good correspondence, provided the system remains within the weakly nonlinear regime.

\begin{figure}
    \centering
    \includegraphics[width=0.5\linewidth]{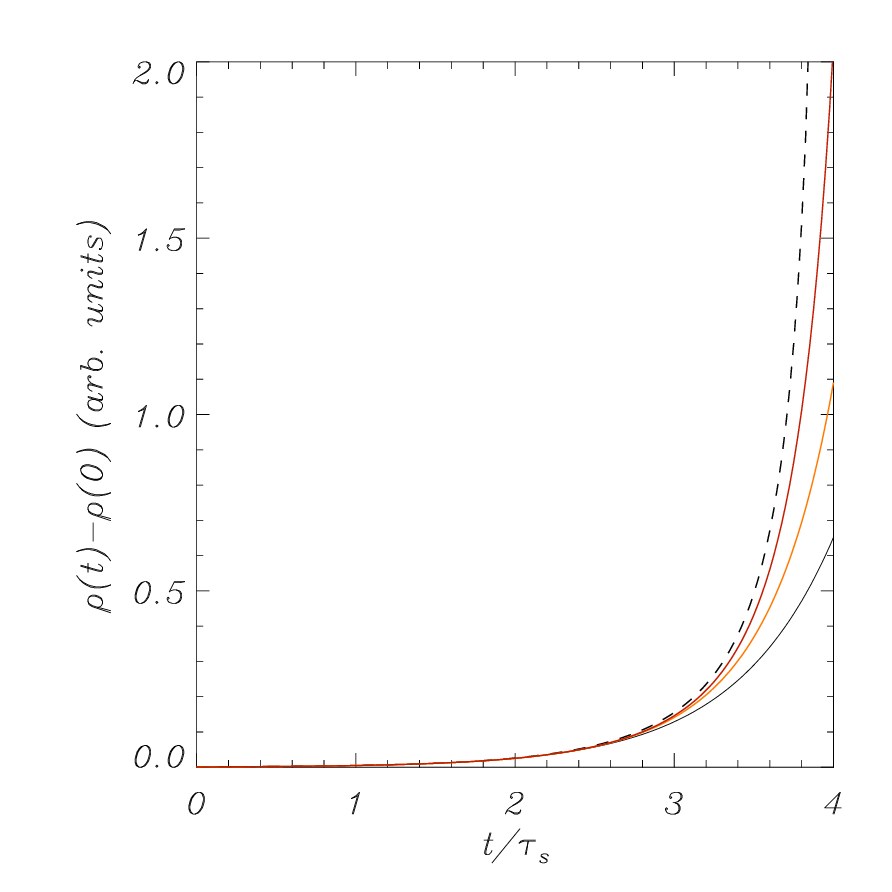}
    \caption{Temporal evolution at the center of the domain ($x = 0$) of the density fluctuation obtained from the simulation, normalized by the initial density $\rho_0$, for Case 1 (dashed curve). The solid black line represents the linear analytical prediction characterized by the growth rate $\sigma$. The orange line denotes the analytical approximation truncated at second order, which includes the leading nonlinear correction evolving with the characteristic rate $2\sigma$. The red line represents the analytical approximation truncated at fourth order in the expansion, i.e., additionally incorporating nonlinear corrections associated with $3\sigma$ and $4\sigma$.}
    \label{fig:denstemp}
\end{figure}

At this stage, we are able to conduct a systematic assessment of the anticipated limitations of our analytical framework. This assessment relies both on the arguments presented in Section~\ref{regularapproach0} concerning the amplitudes of the different modes and on a detailed comparison with the numerical simulation data. In particular, we employ Eq.~(\ref{eq:breakreg}) to compute the times $t_n$ at which the regular perturbative expansion loses validity. This computation involves the parameter $\sigma$, the excitation amplitude $\epsilon$, and the mode amplitudes evaluated at successive perturbative orders. 
For Case 1 and for the density field, this procedure yields, for instance, $t_1 = 4.26\tau_s$ and $t_2 = 4.19\tau_s$, values that are in very good agreement with the breakdown times inferred from Figure~\ref{fig:Fouierk} (see vertical dotted lines). In that figure, the breakdown times are identified with the intersection points of the straight lines associated with the corresponding perturbative orders, namely the pair $(0,0)$–$(\sigma,k_0)$ for $t_1$ and $(\sigma,k_0)$–$(2\sigma,2k_0)$ for $t_2$. When the pressure field is analyzed instead, we obtain slightly different breakdown times, $t_1 = 5.63\tau_s$ and $t_2 = 3.55\tau_s$, which are again consistent with the estimates extracted from Figure~\ref{fig:Fouierk} (note that $t_1$ lies outside the range shown in the plot). An analogous level of agreement is found for Case 2. 
These findings demonstrate that explicit analytical expressions for the breakdown times of the regular perturbative expansion can be obtained directly, owing to the known dependence of the mode amplitudes on the relevant system parameters.

To complete the comparison between the numerical and analytical results, Figure~\ref{fig:denstemp} presents the temporal evolution of the density at \(x = 0\), obtained from the numerical simulations and from the corresponding analytical predictions, in a manner analogous to Figure~\ref{fig:comparregul}. The density at the center of the domain exhibits a monotonic increase in time as a consequence of condensate formation. This comparison clearly indicates that nonlinear effects yield an additional amplification of the instability beyond the linear growth regime (see solid black curve). The inclusion of the second-order contribution (solid orange curve) results in an improved quantitative agreement with the simulation data. A substantially closer agreement is achieved when third- and fourth-order corrections are incorporated (red line), which have been computed using the procedure described in Section~\ref{sechighord}. Note that in contrast to the prediction of the zero-dimensional isochoric model, see Figure~\ref{fig:timeevol}, the nonlinear contributions in this case act to enhance, rather than to decrease, the linear growth of the instability.

\begin{figure}
    \centering
    \includegraphics[width=0.5\linewidth]{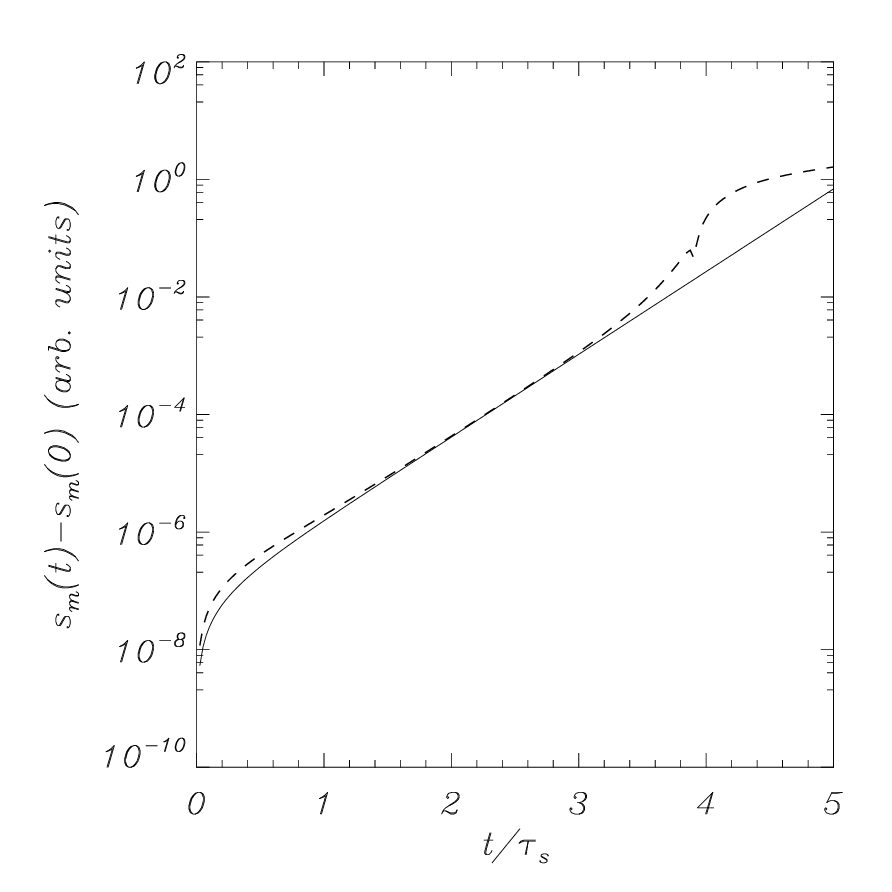}
    \caption{Temporal evolution of the mean specific entropy of the system obtained from numerical simulations for Case 1 (dashed curve), computed according to Eq.~(\ref{eq:entropy}). The solid curve represents the corresponding analytical prediction given by Eq.~(\ref{eq:entropymeantot}), which exhibits exponential growth with a characteristic rate of $2\sigma$. }
    \label{fig:entropy}
\end{figure}

Finally, it is instructive to revisit the earlier discussion of the entropy. The mean specific entropy obtained from the numerical simulations according to Eq.~(\ref{eq:entropy}) is shown in Figure~\ref{fig:entropy} (dashed line), where it exhibits a clearly exponential temporal growth. From an analytical perspective, this quantity comprises products of first-order contributions in addition to purely second-order pressure terms, as specified in Eq.~(\ref{eq:entropymeantot}). The theoretically predicted growth rate of $2\sigma$, together with the corresponding amplitude of the mean specific entropy, is accurately reproduced by the simulation data, at least within the weakly nonlinear regime.

\section{Summary and discussion}

We have investigated the weakly nonlinear evolution of the thermal (entropy) mode in a radiatively active, conducting, compressible gas, with the specific aim of clarifying how initially small thermal-mode perturbations evolve toward condensation and why low-order nonlinear reductions may fail in this problem. Our approach combined (i) a zero-dimensional reduction that exposes the phase-space structure of the thermal problem in its most reduced form, (ii) direct numerical solutions of the full one-dimensional (1D) hydrodynamic equations with radiative losses and thermal conduction, and (iii) an analytical regular-perturbation expansion that extends the classical linear thermal-mode eigenfunction beyond leading order.

A key message from the zero-dimensional isochoric model is that “saturation,” in the sense of the approach to a stable equilibrium, is not generally captured quantitatively by a quadratic or cubic Taylor truncation of the radiative-loss function about the initial unstable state. Such low-order local approximations may reproduce the earliest departure from equilibrium and may even exhibit apparent saturation, but they typically predict incorrect transient behaviour and an incorrect asymptotic temperature when the final equilibrium is far from the state about which the expansion is performed. In practice, several higher-order terms are required for quantitative agreement with the full numerical solution. This result does not question the validity of Landau-type amplitude equations within their usual near-threshold, small-amplitude regime. Rather, it indicates that a low-order local description should not generally be extrapolated to represent the complete transition toward a distant final thermal state. The zero-dimensional analysis therefore provides a useful conceptual framework for understanding the finite domain of validity of weakly nonlinear reductions in the full one-dimensional problem.

For the one-dimensional configuration, we solve the fully compressible governing equations for a single-component fluid, supplemented by boundary conditions that enforce zero net mass and energy flux across the domain boundaries. We hypothesize that these boundary constraints may inhibit the development of thermal non-equilibrium (TNE) cycles, in contrast to previous evaporation–condensation models \citep[see][]{antiochosklimchuk1991,karpenetal2005,xiaetal2011,lunaetal2012,klimchuk2019}, which allow mass and energy exchange with the chromosphere. A detailed analysis of TNE cycles, however, lies beyond the primary scope of the present study.

Linear stability analysis yields the classical Field dispersion relation. Focusing on the thermal branch, the leading-order perturbative solution for density, pressure, velocity, and temperature is proportional to $\cos(k_0x)e^{\sigma t}$ or $\sin(k_0x)e^{\sigma t}$, where  $\sigma>0$ corresponds to the unstable thermal mode and $v_c = \sigma/k_0$ defines an associated condensation speed. The corresponding eigenfunction structure entails a converging flow toward the domain center, a growing central density enhancement, a local pressure reduction, and a concomitant temperature decrease—the linear signature of nascent condensation.

Direct numerical integration of the governing nonlinear partial differential equations, initialized with the thermal-mode eigenfunction, corroborates this linear picture at early times but also demonstrates the rapid onset of strongly nonlinear behavior. As the instability evolves, the velocity field steepens and develops shock-like profiles, the mass density becomes increasingly concentrated near the domain center, and the spatially averaged pressure undergoes a systematic drift, decreasing in Case 1 and increasing in Case 2. A Fourier decomposition of the evolving fields offers a concise characterization of the nonlinear regime: higher-wavenumber components exhibit systematic growth and attain dynamical relevance, signifying that the solution rapidly departs from a single-mode description.

To connect the regime of strictly linear growth with the emergence of strongly nonlinear dynamics, we construct a regular perturbation expansion in a small amplitude parameter $\epsilon$. Specifically, we represent $\rho$, $v$, $p$, and $T$ as asymptotic series in $\epsilon$ and solve the resulting hierarchy of equations order by order. At $\mathcal{O}(\epsilon)$, this procedure recovers the classical thermal-mode eigenfunction. The principal new analytical result is the explicit determination of the $\mathcal{O}(\epsilon^2)$ correction, obtained by solving the inhomogeneous second-order system in which the forcing arises from quadratic products of the first-order fields. The second-order solution exhibits two structurally significant characteristics:

\begin{enumerate}
\item \emph{Generation of slaved harmonics.} The $\mathcal{O}(\epsilon^2)$ fields exhibit a spatially oscillatory contribution at wavenumber $2k_0$ (corresponding to half the fundamental wavelength), thereby demonstrating explicitly that nonlinear interactions give rise to higher harmonics that are \emph{slaved} to the primary thermal mode, rather than constituting independent secondary instabilities. This furnishes an analytical rationale for the Fourier-space behaviour observed in the numerical simulations, in which the $2k_0$ component appears at early times and subsequently grows in a systematic manner. The associated temporal dependence is of the form $e^{2\sigma t}$.

\item \emph{Non-oscillatory modification of the mean state.} The second-order pressure field contains a spatially uniform ($k=0$) component that modifies the domain-averaged pressure and temperature. This mean contribution can be positive, negative, or vanish at a critical wavenumber. In contrast, the mean density is constrained by total mass conservation and thus cannot change at this order, whereas the mean temperature exhibits a drift whose sign is determined by the equilibrium parameters, the radiative loss function, and the wavenumber of the initially excited thermal mode. The critical wavenumber for the mean temperature generally differs from that for the mean pressure. Consequently, already at the leading nonlinear order, the thermal mode not only reorganizes the spatial structure of the perturbations but also drives a non-oscillatory evolution of the mean thermodynamic state. The initial finite-wavenumber perturbation does not excite the linear isochoric eigenmode. No independent isochoric contribution growing at its intrinsic rate $D$ is identified in either the one-dimensional numerical simulations or the retained weakly nonlinear solution; the leading mean contribution grows instead at $2\sigma$. The generation of a $k=0$ Fourier component is therefore not equivalent to the excitation of an independent isochoric instability; the forced mean contribution can arise even when the linear isochoric mode is stable.
\end{enumerate}

A central consequence of the weakly nonlinear solution is that higher-order corrections inherently develop temporal dependencies of the form $e^{2\sigma t}$, $e^{3\sigma t}$, $e^{4\sigma t}$ and higher harmonics, mirroring the structure encountered in the zero-dimensional regular expansion. Although these contributions may initially be small in amplitude, their more rapid exponential growth ensures that they inevitably become comparable to the leading-order $e^{\sigma t}$ term after a finite time. This behavior provides a concrete mechanism for the breakdown of the regular perturbation expansion: the asymptotic ordering of terms in time fails once the slaved harmonics attain appreciable magnitude. Accordingly, the emergence and rapid amplification of the $2k_0,3k_0, 4k_0,\dots$ Fourier components should be interpreted as a characteristic signature of the transition from weakly nonlinear evolution to fully developed nonlinear dynamics, rather than as evidence of a distinct secondary instability.

Our analytical and numerical investigations demonstrate that thermal conduction does not significantly alter the system dynamics within the weakly nonlinear regime. In particular, for the parameter range explored in this study, the second-order pressure perturbation is only weakly affected by the inclusion of thermal conduction, and a similar result is obtained for the instability growth rate. It should be emphasized, however, that thermal conduction can have a substantial impact on the formation and characteristics of the stationary state, as illustrated by the equilibrium solutions discussed in \citet{terradasetal2021}. The stationary state is required to satisfy
\begin{align}
H - \rho^2 \Lambda(T) + \frac{\partial}{\partial x}\!\left(\kappa(T)\frac{\partial T}{\partial x}\right)=0.
\end{align}
Because the gas pressure must remain spatially uniform to satisfy force balance in a homogeneous medium, whereas the density and temperature exhibit spatial variations in the presence of a condensation, the radiative losses acquire an explicit spatial dependence (the volumetric heating rate remains spatially uniform in our model). As a result, these radiative losses can only be balanced by an appropriately spatially varying conductive heat flux, represented by the $x$-dependent thermal conduction term. This requirement underlies the crucial role of thermal conduction in establishing and maintaining equilibrium.

Collectively, the zero-dimensional and one-dimensional analyses presented in this work demonstrate that the thermal mode is intrinsically susceptible to multiscale nonlinear evolution. Even when the instability is initiated as a pure thermal eigenmode, nonlinear mode coupling promptly generates a cascade of higher harmonics and induces a systematic modification of the mean state, most prominently expressed through variations in the mean pressure and temperature. These results elucidate why low-order amplitude-equation models may be inadequate: truncations that retain only the primary mode and a limited subset of nonlinear interactions cannot simultaneously represent (i) the growth and feedback of slaved harmonics, which may exhibit augmented exponential amplification rates, and (ii) the simultaneous evolution of the spatially averaged background state. From this standpoint, the onset of condensation is not accurately characterized as a simple “saturation’’ of a single unstable mode, but rather as a process in which nonlinear steepening, harmonic generation, and mean-state drift collectively act to drive the system beyond the regime of applicability of regular perturbation theory.

Several natural extensions of this study suggest themselves. First, it is desirable to derive, where possible, uniform asymptotic representations that remain valid beyond the breakdown time of the regular perturbation expansion. This could, for example, be achieved by employing multiple-scale techniques or by constructing composite asymptotic expansions that treat the mean state and the higher harmonics on an equal footing. In this context, Borel–Pad\'e resummation, understood as a procedure for extracting a meaningful analytic function from a perturbation series with poor convergence properties, or even from a divergent series, may be applicable to the present problem. Additionally,
non-modal stability analysis provides a complementary approach to this problem, as illustrated in studies of the magnetorotational and tearing instabilities \citep{squirebhattacharjee2014,mactaggart2018}. Even in the present uniform model without thermal conduction, the linear evolution matrix is generically non-normal. Non-normality and the corresponding optimal finite-time amplification depend on the choice of inner product. A physically motivated perturbation norm would therefore be needed to assess the significance of non-modal amplification in non-uniform coronal loops. For arbitrary initial disturbances, non-orthogonal eigenfunctions may permit transient amplification beyond that inferred from individual eigenvalues. By contrast, the initial condition in our study is a single linear eigenfunction, whose linear evolution is exactly exponential. The breakdown of the regular perturbation expansion demonstrated here arises from nonlinear forcing and the resulting growth hierarchy, not from linear non-normality. Whether non-modal amplification of more general initial perturbations can accelerate the transition to nonlinear condensation is an interesting question for future work. Second, it would be beneficial to systematically quantify the dependence of the breakdown time on the initial perturbation amplitude, on the domain size (parameterized by $k_0$), and on the specific functional forms of the radiative-loss and thermal-conduction laws. 
Third, although the present analysis is confined to one-dimensional hydrodynamics, the same mechanism of slaved-harmonic growth is expected to exhibit nontrivial couplings with anisotropic thermal conduction, magnetic tension, and gravitational stratification when extended to more realistic multidimensional geometries.

Finally, in the present work we have focused on the excitation of a single, spatially pure thermal mode; however, in realistic settings the initial disturbance is expected to comprise a spectrum of wavenumbers. Such broadband perturbations may also excite the acoustic branches, which, depending on the thermodynamic parameters and thermal conduction, may be damped or overstable. A systematic analysis of the coupled evolution of thermal and acoustic components in this more general setting constitutes an important direction for future research.
Advancing these lines of inquiry will help to bridge analytically tractable weakly nonlinear theory with the strongly nonlinear condensation regime that is most directly relevant to the formation of multiphase structure in astrophysical plasmas.


\section*{Acknowledgments}
\noindent This publication is part of the R+D+i project PID2023-147708NB-I00, financed by MCIN/AEI/10.13039/501100011033.

\appendix
\section{Expansion of the Hydrodynamic Equations in $\epsilon$}\label{sec:app1}
\numberwithin{equation}{section}

We carry out a systematic perturbative expansion of the governing hydrodynamic equations, Eqs.~(\ref{eq:mass})--(\ref{eq:temp}), in powers of the small, dimensionless parameter $\epsilon$, retaining all contributions up to and including order $\epsilon^{2}$. The analysis employs the ideal-gas equation of state as the constitutive relation, thereby providing the thermodynamic closure required to truncate the ensuing hierarchy of perturbation equations.

A consistent expansion of the ideal-gas law in powers of $\epsilon$ yields, at successive orders,

$\mathcal{O}(1)$:
\begin{align}
    p_0 &= \frac{R}{\bar{\mu}}\,\rho_0 T_0,
\end{align}

$\mathcal{O}(\epsilon)$:
\begin{align}
    \frac{p_1}{p_0} &= \frac{\rho_1}{\rho_0} + \frac{T_1}{T_0},
\end{align}

$\mathcal{O}(\epsilon^2)$:
\begin{align}
    \frac{p_2}{p_0} &= \frac{\rho_2}{\rho_0} + \frac{T_2}{T_0} 
    + \frac{\rho_1}{\rho_0}\frac{T_1}{T_0}.
    \label{eq:appendixT2}
\end{align}
These relations are subsequently used to express the temperature perturbations $T_1$, $T_2$, and $T_3$ in terms of the corresponding pressure and density perturbations $p_1$, $\rho_1$, $p_2$, $\rho_2$, $p_3$, and $\rho_3$.

\noindent From the continuity equation, one obtains

$\mathcal{O}(1)$:
\begin{align}
    \frac{\partial \rho_0}{\partial t} &= 0,
\end{align}
which implies that $\rho_0$ is temporally constant, in accordance with the underlying assumption of a stationary background state.

$\mathcal{O}(\epsilon)$:
\begin{align}
    \frac{\partial \rho_1}{\partial t} &= -\rho_0 \frac{\partial v_1}{\partial x},
\end{align}

$\mathcal{O}(\epsilon^2)$:
\begin{align}
    \frac{\partial \rho_2}{\partial t} &= -\frac{\partial}{\partial x}\left(\rho_1 v_1 + \rho_0 v_2\right).
    \label{eq:dens2}
\end{align}

\noindent The momentum equation yields

$\mathcal{O}(1)$:
\begin{align}
    \frac{\partial p_0}{\partial x} &= 0,
\end{align}
indicating that $p_0$ is spatially uniform, again consistent with the assumed homogeneous equilibrium.

$\mathcal{O}(\epsilon)$:
\begin{align}
    \rho_0 \frac{\partial v_1}{\partial t} &= -\frac{\partial p_1}{\partial x},
\end{align}

$\mathcal{O}(\epsilon^2)$:
\begin{align}
    \rho_0 \frac{\partial v_2}{\partial t} &= -\frac{\partial p_2}{\partial x}
    - \rho_1 \frac{\partial v_1}{\partial t}
    - \rho_0 v_1 \frac{\partial v_1}{\partial x}.
    \label{eq:v2}
\end{align}

\noindent The pressure (energy) equation assumes the form

$\mathcal{O}(1)$:
\begin{align}
    \frac{\partial p_0}{\partial t} &= (\gamma - 1)\left(H - \rho_0^2 \Lambda_0\right),
\end{align}
which must vanish under the assumption that $p_0$ is temporally constant. This requirement implies
\begin{align}
    H = \rho_0^2 \Lambda_0,
\end{align}
as expected for a thermodynamic equilibrium configuration.

$\mathcal{O}(\epsilon)$:
\begin{align}
    \frac{\partial p_1}{\partial t} 
    &= -\gamma p_0 \frac{\partial v_1}{\partial x}
    + (\gamma - 1)\left[
        -\rho_0^2 T_1 \Lambda'_0
        - 2 \rho_0 \rho_1 \Lambda_0
        + \kappa_0 \frac{\partial^2 T_1}{\partial x^2}
    \right],
\end{align}

$\mathcal{O}(\epsilon^2)$:
\begin{align}
    \frac{\partial p_2}{\partial t} 
    &= -\frac{\partial p_1}{\partial x} v_1
       - \gamma p_1 \frac{\partial v_1}{\partial x}
       - \gamma p_0 \frac{\partial v_2}{\partial x}
    \nonumber \\ &\quad
    + (\gamma - 1)\bigg(
        -2 \rho_0 \rho_2 \Lambda_0
        - \rho_1^2 \Lambda_0
        - 2 \rho_0 \rho_1 T_1 \Lambda'_0
        - \rho_0^2 T_2 \Lambda'_0
        - \frac{1}{2} \rho_0^2 \Lambda''_0 T_1^2
    \bigg)
    \nonumber \\ &\quad
    + (\gamma - 1)\bigg(
        \kappa_0 \frac{\partial^2 T_2}{\partial x^2}
        + \kappa'_0 \left(\frac{\partial T_1}{\partial x}\right)^2
        + \kappa'_0 T_1 \frac{\partial^2 T_1}{\partial x^2}
    \bigg).
    \label{eq:press2}
\end{align}

\section{Dispersion relation}\label{sec:app2}
\numberwithin{equation}{section}

Starting from the first-order perturbation equations derived in Appendix ~\ref{sec:app1}, we obtain, for completeness, the following cubic dispersion relation for the complex growth rate $\sigma$:
\begin{align}
\sigma^3
&+(\gamma-1)\left[\frac{\rho_0^2 T_0}{p_0}\Lambda'_0+\kappa_0\frac{T_0}{p_0}k^2\right] \sigma^2
+\gamma\frac{p_0}{\rho_0}k^2 \sigma\nonumber \\
&+(\gamma-1)\left[\rho_0 T_0 \Lambda'_0 k^2-2\rho_0 \Lambda_0 k^2+\kappa_0\frac{T_0}{\rho_0}k^4\right]
=0,
\end{align}
which is formally equivalent to the dispersion relation originally derived by \citet{field1965}, although it is expressed here in a different notation.
At the Field wavenumber, the coefficient of the independent term vanishes, which occurs for
\begin{eqnarray}
k_F^2=\frac{\rho_0^2\left(2 \Lambda_0-T_0 \Lambda'_0\right)}{\kappa_0 T_0}.
\end{eqnarray}
In the long-wavelength limit (i.e. for small wavenumbers, $k \to 0$), the thermal (entropy) mode admits the following asymptotic expansion:
\begin{align}
    \sigma \approx 
    -(\gamma-1)\frac{\rho_0^2 T_0}{p_0}\Lambda'_0
    +\left[
        \frac{p_0^2 \big((\gamma -1) T_0 \Lambda'_0+2 \Lambda_0\big)}{(\gamma -1) \rho_0^3 T_0^2 {\Lambda'_0}^2}
        -(\gamma -1)\frac{T_0 \kappa_0}{p_0}
    \right] k^2, \label{eq:sksmall}
\end{align}
which is identical to Eq.~(31) of \citet{felsyetal2026}, modulo differences in notation too. This expression is employed in the main body of the article. The first term is precisely Eq.~(\ref{eq:growth}).

\section{Entropy in the Weakly Nonlinear Regime}\label{sec:app3}
\numberwithin{equation}{section}

By employing the first-order expressions for the pressure and density perturbations, it follows that
\begin{align}
\frac{p}{\rho^\gamma}
&= \frac{p_0}{\rho_0^\gamma}
\left(1 + \epsilon \frac{p_{11}}{p_0} \cos(k_0 x)e^ {\sigma t}\right)
\left(1 + \epsilon \frac{\rho_{11}}{\rho_0} \cos(k_0 x) e^ {\sigma t}\right)^{-\gamma} \nonumber \\
&\approx \frac{p_0}{\rho_0^\gamma} \Bigg[
1 + \epsilon \left( \frac{p_{11}}{p_0} - \gamma \frac{\rho_{11}}{\rho_0} \right) \cos(k_0 x) e^ {\sigma t} \nonumber \\
&\quad\quad\quad\;\; + \epsilon^2 \gamma \left(
\frac{\gamma+1}{2} \frac{\rho_{11}^2}{\rho_0^2}
- \frac{p_{11}}{p_0} \frac{\rho_{11}}{\rho_0}
\right) \cos^2(k_0 x) e^{2 \sigma t}
\Bigg],\label{eq:entropy1}
\end{align}
where we have used the binomial expansion $(1 + y)^n \approx 1 + n y + \frac{n(n-1)}{2} y^2$ for $|y| \ll 1$.  

Similarly, using the series expansion $\log(1 + y) \approx y - y^2/2$ and retaining terms up to second order in $\epsilon$, one obtains
\begin{align}
\log \frac{p}{\rho^\gamma}
\approx \log \frac{p_0}{\rho_0^\gamma}
+\epsilon \left(
\frac{p_{11}}{p_0}
- \gamma \frac{\rho_{11}}{\rho_0}
\right) \cos(k_0 x) e^ {\sigma t}+ \epsilon ^2 \frac{1}{2} \left(
\gamma \frac{\rho_{11}^2}{\rho_0^2}
- \frac{p_{11}^2}{p_0^2}
\right) \cos^2(k_0 x) e^{2 \sigma t}.
\end{align}
Now using the trigonometric identity $\cos^2(k_0 x) =  \frac{1}{2} + \frac{1}{2} \cos(2 k_0 x)$, the spatially averaged entropy defined by Eq.~(\ref{eq:entropy}) is found to reduce to 
\begin{align}
s_m(t)
&\approx c_v \epsilon^2 \frac{1}{4}
\left(
\gamma \frac{\rho_{11}^2}{\rho_0^2}
- \frac{p_{11}^2}{p_0^2}
\right) e^{2 \sigma t} + s_{m0} \nonumber \\
&= c_v \epsilon^2 \frac{1}{4} \gamma
\left(
1 - \gamma \frac{v_c^4}{c_s^4}
\right) e^{2 \sigma t} + s_{m0}.\label{eq:entropymean}
\end{align}
This is because, upon integration over the spatial coordinate, only those terms that are independent of \(x\) remain, and this requirement is satisfied exclusively by the second-order contributions (which also contain a term proportional to \(\cos(2k_0 x)\), whose integral vanishes over the spatial domain).

It is important to emphasize that the second-order contributions appearing in the expression for the spatially averaged entropy arise from products of first-order terms in \(\epsilon\). When the genuinely second-order perturbative contributions are also retained in Eq.~(\ref{eq:entropy1}), the resulting expression takes the form
\begin{align}
s_m(t)
&\approx c_v \epsilon^2\left[\frac{1}{4} \gamma
\left(
1 - \gamma \frac{v_c^4}{c_s^4}
\right) +\frac{p_{20}}{p_0}\right]e^{2 \sigma t} + s_{m0},\label{eq:entropymeantot}
\end{align}
where the contribution proportional to \(p_{20}\) provides an additive correction to the previously derived expression in Eq.~(\ref{eq:entropymean}). Depending on the sign of the first term in Eq.~(\ref{eq:entropymeantot}), which can be either negative or positive, and on the specific value of \(p_{20}\) (which may likewise assume positive or negative values), the mean specific entropy of the system may either increase or decrease as a function of time.

\section{Second order calculations}\label{sec:secondorder}
\numberwithin{equation}{section}

By substituting Eq.~(\ref{eq:second1}) into Eq.~(\ref{eq:second3}) and differentiating Eq.~(\ref{eq:second2}) with respect to $x$, we obtain the following inhomogeneous second-order ordinary differential equation for $\bar{p}_2(x)$:
\begin{align}
\left(\frac{C}{4 \sigma^2}-\frac{G}{2\sigma\rho_0}\right)\frac{d^2 \bar{p}_2}{d x^2}(x)&+(D-2\sigma) \bar{p}_2(x)=\nonumber\\
&\left(\frac{C}{2 \sigma}k_0 \rho_0 v_c-A\right)  \sin^2(k_0 x)+\left(-\frac{C}{2 \sigma}k_0 \rho_0 v_c-B\right) \cos^2(k_0 x).\label{eq:secondpres}
\end{align}
The general solution of Eq.~(\ref{eq:secondpres}) is given by the sum of the corresponding homogeneous solution and a particular solution. The homogeneous solution takes the form
\begin{align}
    \bar{p}_{2h}(x)=c_1 e^{X x}+ c_2 e^{-Xx},
\end{align}
where $c_1$ and $c_2$ are integration constants, and $X$ is a parameter, which may be either real or purely imaginary, defined by
\begin{align}
    X=-2 \sigma \sqrt{\frac{-\rho_0 (D-2\sigma)}{-2\sigma G+C\rho_0}}.
\end{align}
The particular solution to Eq.~(\ref{eq:secondpres}) is
\begin{align}\label{eq:solparticular}
    \bar{p}_{2p}(x)=\frac{1}{2}\frac{A +B }{2\sigma-D}+\frac{1}{2} \sigma \rho_0 F\cos(2 k_0 x),
\end{align}
where, for convenience, we introduce the auxiliary quantity
\begin{align}
    F=\frac{\sigma (B-A)+C k_0 \rho_0 v_c}{(2\sigma-D) \sigma^2 \rho_0-k_0^2(2\sigma G-C\rho_0)}
     =\frac{v_c}{k_0}\frac{(B-A)+C \rho_0}{(2\sigma-D) v_c^2 \rho_0-(2\sigma G-C\rho_0)},
\end{align}
which has dimensions of velocity times length. The second-order pressure perturbation must satisfy the reflecting conditions and the even, $L$-periodic symmetry class of the primary mode. Away from a spatial resonance at the prescribed temporal exponent $2\sigma$, the homogeneous spatial contribution $\bar{p}_{2h}$ cannot satisfy these conditions nontrivially; hence we set $c_1=c_2=0$. This choice concerns the spatial homogeneous solution at fixed exponent $2\sigma$; freely evolving temporal solutions are not retained in the regular perturbation expansion. In contrast, the particular solution given by Eq.~(\ref{eq:solparticular}) is explicitly periodic: it possesses wavenumber $2k_0$, i.e.\ twice the wavenumber of the first-order perturbation, together with a constant (zero-wavenumber) component. This wavenumber doubling (equivalently, wavelength halving) is a canonical signature of slave harmonic generation in weakly nonlinear systems. Thus, upon retaining terms up to second order in $\epsilon$, the pressure perturbation is expressed as
\begin{align}
    p_2(x,t)=\frac{1}{2}\left(\frac{A +B }{2\sigma-D}+ v_c\rho_0 k_0F\cos(2 k_0 x)\right)e^{2 \sigma t},\label{eq:secondpresnoc}
\end{align}
whereas the associated density and velocity perturbations, obtained from Eqs.~(\ref{eq:second1}) and (\ref{eq:second2}), are given by
\begin{align}
    \rho_2(x,t)&=-\frac{1}{2}\rho_0\left(\frac{k_0 F}{v_c}-1\right)\cos(2 k_0 x)\, e^{2 \sigma t},\\
    v_2(x,t)&=\frac{1}{2} k_0 F \sin(2 k_0 x)\, e^{2 \sigma t}.
\end{align}

\bibliography{jaume}

\end{document}